\documentclass[sigconf, nonacm]{acmart}

\usepackage{algorithmic}
\usepackage{algorithm}
\usepackage{array}
\usepackage{multirow}
\usepackage{textcomp}
\usepackage{url}
\usepackage{verbatim}
\usepackage{tikz}
\usetikzlibrary{arrows.meta,calc,positioning,backgrounds}

\usepackage{kotex}
\usepackage[n, advantage, adversary, sets, probability]{cryptocode}

\newcommand{\ours}{ENCORE}

\begin{document}
\settopmatter{authorsperrow=4}%
\title{\ours{}: Private Retrieval Beyond Vector Similarity}

\author{Yunki Kim}
\authornote{Yunki Kim and Sunpill Kim contributed equally to this work.}
\authornote{Department of Mathematics \& Research Institute for Natural Science.}
\affiliation{%
  \institution{Hanyang University}
  \city{Seoul}
  \country{South Korea}
}
\email{yunki@hanyang.ac.kr}

\author{Sunpill Kim}
\authornotemark[1]
\authornote{Department of Computer Science.}
\affiliation{%
  \institution{Sookmyung Women's University}
  \city{Seoul}
  \country{South Korea}
}
\email{ksp0352@sookmyung.ac.kr}

\author{Hyunjung Son}
\authornotemark[2]
\affiliation{%
  \institution{Hanyang University}
  \city{Seoul}
  \country{South Korea}
}
\email{dk9050rx@hanyang.ac.kr}

\author{Jae Hong Seo}
\authornotemark[2]
\authornote{Corresponding author.}
\affiliation{%
  \institution{Hanyang University}
  \city{Seoul}
  \country{South Korea}
}
\email{jaehongseo@hanyang.ac.kr}

\begin{abstract}
Information retrieval (IR) is widely used to obtain information relevant to a query, and a query reveals what its user intends to do; in retrieval-augmented generation (RAG), every user prompt becomes such a query. Private retrieval (PR) hides the query from the IR server, but so far at a large cost in retrieval quality: with the same encoder, Tiptoe, PACMANN and PILLAR reach only 30--47\%, 54--77\% and 73--91\% of the nDCG@10 of non-private exhaustive search on seven text corpora. All three decide their final order by vector similarity. IR systems, in contrast, generally add a second stage that reranks the candidates with a stronger scorer, such as a cross-encoder, and adding such a stage to an existing PR protocol is not enough, since its candidates miss too many relevant documents.

This paper presents \ours{}, a two-stage PR protocol that selects candidates with quantized embedding vectors and reranks them with a cross-encoder; the client fetches the records of both stages through private information retrieval (PIR).

Because ranking is the cross-encoder's job, finer quantization buys almost nothing: on NQ, raising the bit budget from one to four bits per dimension lifts ANN recall@10 from 73.4\% to 90.0\% and moves final nDCG@10 by at most 0.75 points. With two bits, the first-stage database is 12.6--13.0 times smaller than at full precision, and \ours{} reaches 94--109\% of the nDCG@10 of non-private exhaustive search on the seven text corpora. Across these corpora, of up to 32.9M passages, and two cross-modal workloads, \ours{} has the highest nDCG@10 on eight of the nine, even when the same cross-encoder reranks the other protocols' candidates. On the text corpora and costed on the same PIR, the two protocols closest to it in quality need 2.8--31.7 times its communication and 1.0--14.5 times its server computation.

\end{abstract}

\maketitle

\section{Introduction}
\label{sec:intro}
\begin{figure*}[t]
\centering
\definecolor{exrel}{RGB}{0,140,0}
\definecolor{exnot}{RGB}{205,0,0}
\definecolor{exunj}{RGB}{160,160,160}
\definecolor{exqbg}{RGB}{243,243,243}
\definecolor{exkey}{RGB}{0,70,170}
\newcommand{\exkey}[1]{\textcolor{exkey}{#1}}
\newcommand{\eximg}[2]{\setlength{\fboxsep}{0pt}\setlength{\fboxrule}{1.2pt}\parbox[c][2.9cm][c]{4.3cm}{\centering\fcolorbox{#2}{white}{\includegraphics[width=4.2cm,height=2.75cm,keepaspectratio]{arXiv/photos/atomic/#1}}}}
\newcommand{\exlbl}[3]{{\footnotesize\textbf{#1}\enspace\textcolor{#2}{#3}}}
\newcommand{\exquery}[1]{\multicolumn{4}{@{}c@{}}{\setlength{\fboxsep}{3pt}\colorbox{exqbg}{\parbox{17.2cm}{\raggedright\sffamily\scriptsize\textbf{Query:}\enspace #1}}}}
\setlength{\tabcolsep}{2pt}
\begin{tabular}{@{}cccc@{}}
\exquery{Robotics. Etymology. The word robotics was derived from the word robot, which was introduced to the public by \exkey{Czech writer Karel \v{C}apek in his play R.U.R. (Rossum's Universal Robots)}, which was published in 1920. The word robot comes from the Slavic word robota, which means work/job. The play begins in a factory that makes artificial people called robots, creatures who can be mistaken for humans -- very similar to the modern ideas of androids. \ldots} \\[3pt]
\eximg{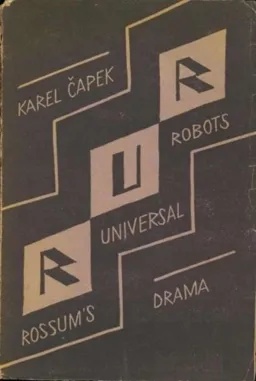}{exrel} & \eximg{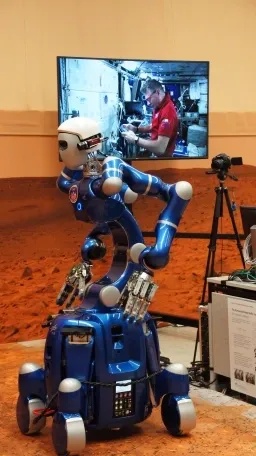}{exnot} & \eximg{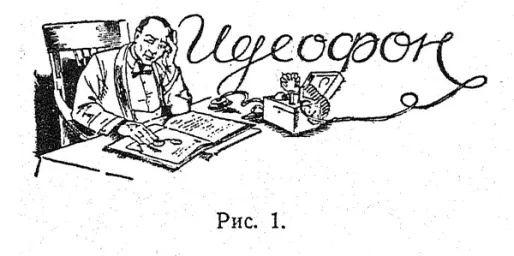}{exunj} & \eximg{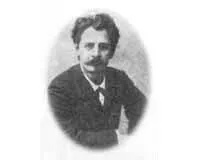}{exunj} \\
\exlbl{\ours{}}{exrel}{relevant, grade 2} & \exlbl{PILLAR}{exnot}{not relevant} & \exlbl{PACMANN}{exunj}{not judged} & \exlbl{Tiptoe}{exunj}{not judged} \\[10pt]
\exquery{Ganges. Geology. \ldots{} The subcontinent's subsequent collision with the Eurasian Plate and subduction under it, gave rise to \exkey{the Himalayas}, the planet's highest mountain ranges. In the former seabed immediately south of the emerging Himalayas, plate movement created a vast trough, which, having gradually been filled with sediment borne by the Indus and its tributaries and \exkey{the Ganges and its tributaries}, now forms the Indo-Gangetic Plain. \ldots} \\[3pt]
\eximg{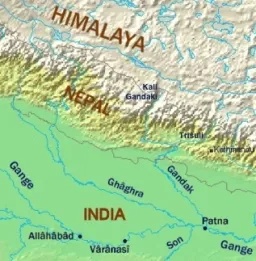}{exrel} & \eximg{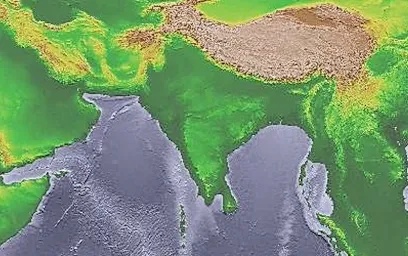}{exnot} & \eximg{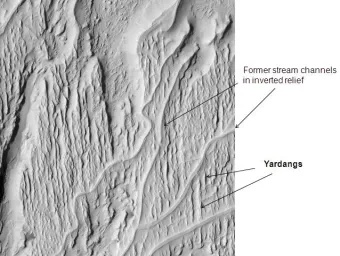}{exunj} & \eximg{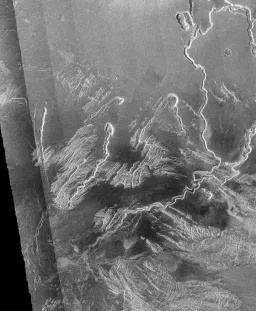}{exunj} \\
\exlbl{\ours{}}{exrel}{relevant, grade 1} & \exlbl{PILLAR}{exnot}{not relevant} & \exlbl{PACMANN}{exunj}{not judged} & \exlbl{Tiptoe}{exunj}{not judged} \\
\end{tabular}
\Description{Two AToMiC text-to-image queries, each followed by the top-ranked image of \ours{}, PILLAR, PACMANN and Tiptoe. For both queries the image of \ours{} is judged relevant, the image of PILLAR is judged not relevant, and the images of PACMANN and Tiptoe are not judged.}
\caption{Top-ranked image for two AToMiC text-to-image queries after the same reranker, \texttt{jina-reranker-m0}, orders each system's top 32 images (Section~\ref{sec:comparison_previous}). Frames give the NIST judgment: green for relevant, red for not relevant, and gray for unjudged. Blue marks our emphasis in the query. Image credits: Appendix~\ref{sec:image_credits}.}
\label{fig:atomic_examples}
\end{figure*}

Information retrieval (IR) is a fundamental building block in a wide range of data-driven applications, including web search (e.g., Google Search), e-commerce search~\cite{nigam2019semantic}, code search (e.g., GitHub Code Search)~\cite{clem2023github}, and retrieval-augmented generation (RAG)~\cite{lewis2020retrieval}. 
In these applications, service providers maintain large collections of data sources, allowing users to retrieve information relevant to their needs.
Users do not hold a copy of these collections: the provider may not offer them for download, and even when it does, a collection of millions of documents is large and keeps changing. Instead, they submit queries to providers, which search their corpora. 
Providing high-quality search results that accurately reflect users' needs is essential for IR systems. To this end, they assign relevance scores to data based on the user's query and rank them. 
However, scoring all data items exactly can be computationally expensive. To balance retrieval quality and computational cost, IR systems often employ an efficient method to select a set of candidates, followed by a more accurate but computationally expensive method to rerank them.
A common reranker is a cross-encoder, a language model that processes the query and each candidate together to capture their contextual relationship~\cite{nogueira2019passage}.

Beyond retrieval quality, IR systems must also protect query privacy, as the queries may reveal sensitive information. Specifically, web search queries may directly contain personal information (e.g., through ego-surfing) or indirectly reveal users' health conditions (e.g., medication searches), or interests (e.g., political issues)~\cite{jones2007know,peddinti2014web}. 
Query privacy requires more than simply hiding the original query text; 
a query embedding can be used for embedding inversion attacks to reconstruct the text~\cite{morris2023text}. Moreover, access patterns, such as which data items are accessed during retrieval, may also reveal information about the query~\cite{islam2012access,cash2015leakage,lacharite2018improved}.
Therefore, it requires concealing all the query representations and query-dependent information exposed during the retrieval process.
We refer to IR with query privacy as \emph{private retrieval} (PR): 
The client obtains data relevant to its query from a server-hosted corpus without revealing any information about the query to the server. Only the query is protected: the client learns the records it fetches, and we do not hide the corpus from the client.

Recently, efficient PR protocols~\cite{henzinger2023private, zhou2025pacmann,nguyen2026pillar} over large corpora have been proposed. However, these protocols can suffer substantial losses in retrieval quality, as measured by normalized discounted cumulative gain (nDCG)~\cite{jarvelin2002cumulated}.
Specifically, Tiptoe~\cite{henzinger2023private} and PACMANN~\cite{zhou2025pacmann}
rank documents based on the similarity between query and document embedding vectors, and achieve only
30--47\% and 54--77\% of the nDCG@10 of non-private exhaustive search with the same encoder,
respectively.
Meanwhile, PILLAR~\cite{nguyen2026pillar} adopts a two-stage hybrid approach that selects candidates with BM25~\cite{robertson2009probabilistic}, a keyword-based ranking, and reranks them by embedding similarity, resulting in a 9--27\% loss in nDCG@10 against the same reference.
These protocols share one feature: vector similarity decides their final ranking. Adding a cross-encoder does not close the gap. When the same cross-encoder reranks each protocol's top 32 on NQ, Tiptoe, PACMANN and PILLAR reach 31.39, 54.21 and 56.38 nDCG@10 where \ours{} reaches 61.24, since a reranker can only reorder what it receives: their 32 candidates hold 40.31, 73.08 and 76.60\% of the judged-relevant documents, ours 84.04\%. 

Our key observation is that a first stage followed by a cross-encoder has a different job. It does not have to rank well; it only has to keep the relevant documents among its candidates, and coarse codes are enough for that. On NQ, going from one to four bits per dimension raises ANN recall@10 from 73.4\% to 90.0\% but moves final nDCG@10 by at most 0.75 points. Two-bit records are 12.6 to 13.0 times smaller than full-precision ones, so at the same PIR cost the client examines far more documents and fetches only 32 texts. 

In this paper, we propose \ours{} (cross-ENCOder REranking), a high-quality PR protocol for server-hosted corpora and clients that keep no copy of the corpus and no PIR hint, only 0.04 to 0.41\,GiB of public metadata. 
It combines efficient private candidate selection with a cross-encoder. 
First, the client privately retrieves quantized embeddings of candidate documents and narrows down the candidates by estimating their vector similarity to the query.
To reduce the size of data the client retrieves, we employ segmented code adjustment quantization (SAQ)~\cite{li2026saq}, which enables candidate selection without retrieving full-precision embeddings.
Next, the client privately retrieves the original documents of the selected candidates and reranks them locally using a cross-encoder. To hide the accessed indices, we use private information retrieval (PIR)~\cite{chor1998private}, which allows the client to retrieve the data without revealing their indices to the server.
Both stages use hintless, server-preprocessing batch PIR. PACMANN and PILLAR build on client-preprocessing PIR, whose client streams the whole PIR database before its first search (2.3 to 18.7\,GiB on NQ and MS~MARCO), streams it again whenever its queries have used up the hint, and has to repair the hint whenever the corpus changes. A provider that does not release its corpus cannot stream it to every client, and one that does can publish the 2-bit index of \ours{} (0.61 and 2.01\,GiB) instead, after which the client needs no PIR in the first stage. We therefore compare the protocols without client-side hints and run PACMANN and PILLAR on the PIR that \ours{} uses (Section~\ref{sec:client_pir}).

\subsection{Contributions}
Our contributions are as follows.
\begin{itemize}
\item We propose \ours{}, a high-quality PR protocol that employs SAQ to efficiently examine a large pool of documents through the private retrieval of compressed embeddings and select promising candidates for local cross-encoder reranking. This approach enables high-quality candidate selection while limiting the number of original documents privately retrieved for reranking, thereby reducing retrieval costs without sacrificing final retrieval quality.  
\item We extensively evaluate \ours{} against existing PR protocols on seven large-scale text and two cross-modal retrieval workloads (Fig.~\ref{fig:atomic_examples}), including applying the same cross-encoder to candidates selected by the protocols. \ours{} has the highest nDCG@10 on eight of the nine workloads. Even with the same cross-encoder, Tiptoe and PACMANN stay 8.34--50.64 and 3.68--26.83 points below \ours{} on every workload; PILLAR stays 0.52--10.77 points below on seven of its eight workloads and leads by 1.71 points on DBpedia, at about 20 times the communication.
\item \ours{} costs 197--527\,MiB and 232--753 server core-seconds on the text corpora. Costed on the same PIR as \ours{}, PACMANN and PILLAR need 2.8--5.2 and 13.8--31.7 times our communication and 1.0--2.5 and 5.1--14.5 times our server computation there. Tiptoe with the same cross-encoder needs only 15--34\% of our communication on the text corpora but scores 17.93--50.64 points lower there, so on no workload is any protocol both more accurate and cheaper than \ours{}.
\item We build a private late-interaction protocol around ColBERTv2~\cite{santhanam2022colbertv2} and LateOn~\cite{sourty2026denseon}, which score with token-level embeddings of queries and documents, and measure what a token-level index costs under PIR. On NQ, reading the token index alone costs 1.8 to 2.9 times the whole first stage of \ours{}, and a search at ColBERTv2's released candidate budget costs 20 to 21 times a search of \ours{}. In quality the two designs are close: LateOn scores 0.78 to 2.87 nDCG@10 points above \ours{} on five of the six corpora and 5.83 below on the sixth. 
\end{itemize}

\section{Related Work}
PR has been studied under various threat models and settings. This section covers systems whose assumptions or scenarios differ from ours, including private approximate nearest neighbor search.

\subsubsection*{Additional Trust Assumptions}
Other systems use trusted execution environments, as in Onyx~\cite{rathee2026onyx}, or non-colluding servers~\cite{servan2022private, zyskind2024don, ming2026p}.
We assume neither: our privacy rests on cryptography alone.

\subsubsection*{Different Scenarios}
Protocols designed for the outsourcing model, such as Compass~\cite{zhu2025compass}, consider that the client encrypts its own database before outsourcing it to a server, whereas we consider server-owned public data. Private key-value retrieval systems, such as Pantheon~\cite{ahmad2022pantheon}, require the client to specify the key of the desired record, whereas we retrieve documents based on their relevance to a query. Moreover, protocols designed for the federated setting, such as C-FedRAG~\cite{addison2024c}, consider a corpus distributed across mutually distrusting data owners that cannot centralize their data, whereas we consider a single server hosting the entire corpus and serving clients that hold no local copy.

\subsubsection*{Database Privacy}
Some systems additionally protect the database from the client, which learns nothing beyond the query result~\cite{chen2020sanns, li2025panther,zhang2026hnsecw,xie2026cosecrag}.
These systems target a strictly harder problem than ours: the scoring and ranking computation must run under homomorphic encryption or secure multi-party computation, which incurs considerably more computation or communication than our setting requires.

\subsubsection*{Our Setting}
Wally~\cite{asi2024wally} and RemoteRAG~\cite{cheng2025remoterag} in Table~\ref{tab:previous} bound query leakage using differential privacy; we exclude them from direct comparison.
The others meet our definition.
Section~\ref{sec:previous} discusses all of these protocols in detail.

\section{Background and Threat Model}
\label{sec:background}
\subsection{Scorers in Information Retrieval}
An IR system measures the relevance between a query and documents, and outputs the most relevant documents.
A \textit{scorer} is a scoring function that assigns a relevance score to a query-document pair.
For example, a language model that outputs a relevance score is a scorer.
With some abuse of terminology, we also call a language model that outputs embeddings a scorer; its relevance score is the similarity between its embeddings of the query and the document.

Classical scorers are term-based, such as tf-idf~\cite{salton1988term} and BM25~\cite{robertson2009probabilistic}, which compute a score by how often the query terms appear in the document.
Since language models capture semantic meaning beyond exact term matches, scorers built on language models have recently been studied~\cite{zhu2025large}.
Scorers using language models differ in how much of their computation must be done at query time~\cite{khattab2020colbert}.
A bi-encoder is a language model that embeds the query and each document separately into a single vector each; its similarity function is a vector similarity, such as the cosine similarity or $L_2$ distance of the two vectors~\cite{reimers2019sentence}.
Since document embeddings are computed offline, a bi-encoder can search a large corpus efficiently.
A cross-encoder, in contrast, is a language model that takes the concatenation of a query and a document as its input and outputs the relevance score.
It scores more accurately but requires a full forward pass for every query-document pair~\cite{thakur2021beir}.
Late interaction lies between the two: it encodes the query and the document separately into one embedding vector per token, precomputing the document side offline; its similarity function sums, over the query token embeddings, each one's maximum similarity to the document token embeddings~\cite{khattab2020colbert}.
It scores more accurately than a bi-encoder, at the cost of storing an embedding per token and comparing every query token with every document token~\cite{thakur2021beir}.

\subsection{Notation}
Let $\mathcal{D}$ denote the set of all possible documents and queries, and let $[N] := \{1, \dots, N\}$.
$|\cdot|$ denotes the number of elements in its input, and $\mathsf{size}(\cdot)$ denotes the number of bits required to represent its input.
A query is an element $\mathsf{query} \in \mathcal{D}$, a database is a tuple $\mathsf{DB} \in \mathcal{D}^{N}$, and we write $\mathsf{DB}[i]$ for its $i$-th document, $i \in [N]$.
We extend it to an index sequence $I \in [N]^{B}$ by $\mathsf{DB}[I] := (\mathsf{DB}[I[1]], \dots, \mathsf{DB}[I[B]])$.
A bi-encoder $\mathsf{Embed} : \mathcal{D} \to \mathbb{R}^{d}$ maps an element of $\mathcal{D}$ to a $d$-dimensional real vector; we overload it to $\mathsf{Embed} : \mathcal{D}^N \to \mathbb{R}^{N \times d}$ element-wise.
A cross-encoder $\mathsf{Cross} : \mathcal{D} \times \mathcal{D} \to \mathbb{R}$ takes as input a query and a document, in that order, and outputs a relevance score for the pair.
We write $\mathsf{DB}' := \mathsf{Embed}(\mathsf{DB}) \in \mathbb{R}^{N \times d}$ and denote vectors in bold: $\mathbf{q} := \mathsf{Embed}(\mathsf{query})$ is the query vector, $\mathbf{d}$ a quantization code, and $\mathbf{c}_i$ a cluster centroid.

\subsection{Threat Model}
A PR protocol runs between two parties, a client and a server.
The server holds a database $\mathsf{DB}$ of $N$ documents, and the client issues at most $Q$ queries, each returning $K$ documents.
The parameters $N$, $Q$, and $K$ are fixed by the protocol and known to both parties.
Let $\mathsf{Setup}$ be a procedure that is run once, before any query, and that outputs a public parameter $\mathsf{pp}$ and an encoded database $\widehat{\mathsf{DB}}$.
The server is semi-honest: it follows the protocol and tries to learn the queries from what it sees.
Query privacy requires that the server learns nothing about queries; we define it by simulation.

\begin{definition}[Query privacy]
\label{def:query-privacy}
A private retrieval protocol is \emph{query private} if there exists a simulator $\mathsf{Sim}$ such that for every database $\mathsf{DB}$ and every probabilistic polynomial-time (PPT) adversary $\adv$ acting as the server,
the views $\mathsf{View}_\mathsf{Real}$ and $\mathsf{View}_\mathsf{Ideal}$ below are computationally indistinguishable in the security parameter $\lambda$, where $(\mathsf{pp}, \widehat{\mathsf{DB}}) \gets \mathsf{Setup}(1^{\lambda}, \mathsf{DB})$:
\begin{itemize}
\item $\mathsf{View}_\mathsf{Real}$ is the view of $\adv(1^{\lambda}, \mathsf{DB}, \mathsf{pp}, \widehat{\mathsf{DB}})$ when it interacts with the real client, where $\adv$ follows the protocol and chooses the client's queries adaptively.
\item $\mathsf{View}_\mathsf{Ideal}$ is the view of $\adv(1^{\lambda}, \mathsf{DB}, \mathsf{pp}, \widehat{\mathsf{DB}})$ interacting with $\mathsf{Sim}(1^{\lambda},\mathsf{pp})$ instead of the client; $\adv$ follows the protocol and adaptively chooses the client's queries.
\end{itemize}
\end{definition}

The simulator $\mathsf{Sim}$ receives the public parameter $\mathsf{pp}$ but no query, so the server's view is independent of what the client searches for, even when the queries are chosen adaptively by the adversary.
The view consists of the messages the client sends, including their number, sizes and order; side-channel attacks, including timing attacks, are out of scope.
Correctness here is not a cryptographic guarantee: the protocol ensures that the client obtains $K$ documents, and Section~\ref{sec:eval} measures how relevant they are.

\subsection{Batch Private Information Retrieval (Batch PIR)}
\label{sec:batchpir}
PIR~\cite{chor1998private} lets a client retrieve the record at a chosen index of a database without revealing the index.
The database may be held by a single server, giving single-server PIR~\cite{kushilevitz1997replication}, or replicated across several servers assumed not to collude; this paper considers only the single-server setting.
Unlike PR, where the client wants the documents relevant to a query, the client here specifies the \emph{exact index} of the record it wants.
Batch PIR retrieves $B$ records at once.
We use probabilistic batch codes (PBC)~\cite{angel2018pir}.
Three public hash functions give every index three candidate buckets among $\lceil 1.5B \rceil$ buckets, and every database record is stored in each of its candidate buckets (fewer than three when two hashes coincide).
The client assigns its $B$ indices to distinct candidate buckets, reassigning placed indices where needed as in cuckoo hashing.
It then runs one single-query PIR per bucket, querying a dummy index in each bucket that received no index.
The number and sizes of the queries are therefore fixed by $B$; with small probability, the hashing fails to place every index, and the definition below includes this probability in $\delta$.

\begin{definition}[Single-Server Batch PIR]
\label{def:pir}
    A batch PIR scheme $\Pi$ with batch size $B$ for a database $\mathsf{DB}_\mathsf{PIR} \in \Sigma^n$ has four algorithms:
    \begin{itemize}
        \item $(\mathsf{pp}, \widehat{\mathsf{DB}}_\mathsf{PIR}) \gets \mathsf{BatchPIR.Setup}(1^{\lambda},\mathsf{DB}_\mathsf{PIR},B)$
        is probabilistic: it takes security parameter $\lambda$, database $\mathsf{DB}_{\mathsf{PIR}}$, and batch size $B$, and outputs public $\mathsf{pp}$ and encoded $\widehat{\mathsf{DB}}_\mathsf{PIR}$.
        \item $(\mathsf{q_{PIR}},\mathsf{s}) \gets \mathsf{BatchPIR.Query}(\mathsf{pp},I)$
        is probabilistic: it takes public parameter $\mathsf{pp}$ and index sequence $I \in [n]^B$, and outputs query $\mathsf{q_{PIR}}$ and per-query client state $\mathsf{s}$.
        \item $\mathsf{a} \gets \mathsf{BatchPIR.Answer}(\mathsf{pp}, \widehat{\mathsf{DB}}_\mathsf{PIR},\mathsf{q_{PIR}})$ is deterministic: it takes public parameter $\mathsf{pp}$, encoded database $\widehat{\mathsf{DB}}_\mathsf{PIR}$, and query $\mathsf{q_{PIR}}$, and outputs answer $\mathsf{a}$.
        \item $\mathsf{D} \gets \mathsf{BatchPIR.Recon}(\mathsf{pp},\mathsf{s},\mathsf{a})$ is deterministic: it takes public parameter $\mathsf{pp}$, per-query client state $\mathsf{s}$, and answer $\mathsf{a}$, and outputs record sequence $\mathsf{D} \in \Sigma^B$.
    \end{itemize}
    The scheme $\Pi$ is $(1-\delta)$-correct if for all PPT adversaries $\adv$,
    \[ \Pr\bigl[\mathsf{Exp}^{\mathsf{corr}}_{\Pi,\adv}(1^\lambda) = 1\bigr]
    \geq 1-\delta,
    \]
    where $\mathsf{Exp}^{\mathsf{corr}}_{\Pi,\adv}$ is defined in Fig.~\ref{fig:exp-pir}.
    $\Pi$ is $Q_\mathsf{BatchPIR}$-query secure if for all PPT adversaries $\adv$ making at most $Q_\mathsf{BatchPIR}$ queries to $\mathcal{Q}_{b}$,
    \[
    \Bigl| \Pr\bigl[\mathsf{Exp}^{0}_{\Pi,\adv}(1^\lambda) = 1\bigr]
    - \Pr\bigl[\mathsf{Exp}^{1}_{\Pi,\adv}(1^\lambda) = 1\bigr] \Bigr| 
    \leq \mathsf{negl}(\lambda),
    \]
    where $\mathsf{Exp}^{b}_{\Pi,\adv}(1^\lambda)$ is defined in Fig.~\ref{fig:exp-pir}.
\end{definition}
In the definition of $(1-\delta)$-correctness, $\delta$ includes the failure probability of the batching construction.
If batching fails, the client drops unassigned indices and issues dummy queries to buckets with no assigned index; a failure changes retrieval, not the server view; supplementary Section~\ref{sec:scope} reports simulated failure rates.
\begin{figure}[t]
\centering
\fbox{\begin{minipage}{0.93\columnwidth}
\procedure{$\mathsf{Exp}^{\mathsf{corr}}_{\Pi,\adv}(1^\lambda)$}{%
  (\mathsf{DB}_\mathsf{PIR},I) \gets \adv(1^\lambda) \\ 
  (\mathsf{pp}, \widehat{\mathsf{DB}}_\mathsf{PIR}) \gets \mathsf{BatchPIR.Setup}(1^{\lambda},\mathsf{DB}_\mathsf{PIR},B) \\
  (\mathsf{q_{PIR}},\mathsf{s}) \gets \mathsf{BatchPIR.Query}(\mathsf{pp},I) \\
  \mathsf{a} \gets \mathsf{BatchPIR.Answer}(\mathsf{pp}, \widehat{\mathsf{DB}}_\mathsf{PIR},\mathsf{q_{PIR}}) \\
  \mathsf{D} \gets \mathsf{BatchPIR.Recon}(\mathsf{pp},\mathsf{s},\mathsf{a}) \\
  \pcreturn \bigl[\, \mathsf{D} = \mathsf{DB}_\mathsf{PIR}[I] \,\bigr]
}
\end{minipage}}

\medskip

\fbox{\begin{minipage}{0.93\columnwidth}
\procedure{$\mathsf{Exp}^{b}_{\Pi,\adv}(1^\lambda)$}{%
  \mathsf{DB}_\mathsf{PIR} \gets \adv(1^\lambda)\\
  (\mathsf{pp}, \widehat{\mathsf{DB}}_\mathsf{PIR}) \gets \mathsf{BatchPIR.Setup}(1^{\lambda},\mathsf{DB}_\mathsf{PIR},B) \\
  \pcreturn \adv^{\mathcal{Q}_{b}}\bigl(1^\lambda, \mathsf{DB}_\mathsf{PIR}, \mathsf{pp}, \widehat{\mathsf{DB}}_\mathsf{PIR} \bigr) \in \{0,1\}
}

\medskip

\procedure{$\mathcal{Q}_{b}(I_0 \in [n]^B, I_1 \in [n]^B)$}{%
  (\mathsf{q_{PIR}},\mathsf{s}) \gets \mathsf{BatchPIR.Query}(\mathsf{pp},I_b) \\
  \pcreturn \mathsf{q_{PIR}}
}
\end{minipage}}
\Description{Pseudocode of the correctness experiment and of the security experiment for batch PIR.}
\caption{Correctness (top) and security (bottom) experiments for batch PIR. In the security experiment, the adversary $\adv$ adaptively makes at most $Q_\mathsf{BatchPIR}$ queries to $\mathcal{Q}_{b}$, each with a pair of index sequences.}
\label{fig:exp-pir}
\end{figure}

\subsection{Approximate Nearest Neighbor Search (ANNS)}
\label{sec:ann}
Given a query vector $\mathbf{q} \in \mathbb{R}^{d}$ and a vector database $\mathsf{DB}' \in \mathbb{R}^{N \times d}$, nearest neighbor search (NNS) returns the $K$ vectors in $\mathsf{DB}'$ most similar to $\mathbf{q}$.
NNS computes an exact similarity between the query and every vector in $\mathsf{DB}'$, while ANNS relaxes how many similarities are computed, how precisely, or both, to cut computation cost. These relaxations are independent; we describe each below.

The first is to compare against only part of the database rather than all. 
IVF~\cite{jegou2011product} partitions the vectors into $L$ clusters with centroids $\mathbf{c}_1, \dots, \mathbf{c}_L$ and, for a query, scores only the $p$ clusters whose centroids are nearest to it.
A graph-based method~\cite{malkov2018efficient,wang2021comprehensive} connects each vector to nearby ones to build a proximity graph.
A search moves from vertex to vertex, at each step computing similarities only for the neighbors of the current vertex and moving to the most similar one so that only a small fraction of the database is ever scored.

The second is to reduce the cost of a single score.
A quantization-based method~\cite{gao2024rabitq,li2026saq,aguerrebere2023similarity} is one such approach: it encodes each vector into a quantization code so that a similarity can be estimated from a query, a code, and the parameters produced during quantization, more cheaply than from the original vectors.
A code may also carry the index of its document; \ours{} needs this, because the client must name, by index, the documents it fetches in the next stage.
We describe quantization by two algorithms:
\begin{itemize}
    \item $(\mathsf{params}, \mathsf{DB}'') \gets \mathsf{Quant}(\mathsf{DB}')$
    is probabilistic: it takes vector database $\mathsf{DB}'$, and outputs parameters $\mathsf{params}$ and database of quantization codes $\mathsf{DB}''$.
    \item $\mathsf{sim} \gets \mathsf{Esti}(\mathsf{params}, \mathbf{q}, \mathbf{d})$
    is deterministic: it takes parameters $\mathsf{params}$, query vector $\mathbf{q}$, and quantization code $\mathbf{d} \in \mathsf{DB}''$, and outputs an estimated similarity $\mathsf{sim}$.
\end{itemize}
With IVF, $\mathsf{Quant}$ also takes the centroids, quantizes each vector against the centroid of its cluster, and includes the centroids in $\mathsf{params}$ so that $\mathsf{Esti}$ can use them.

\section{Previous PR Protocols and Their Limitations}
\label{sec:previous}
Table~\ref{tab:previous} compares the protocols of our setting with \ours{}.
We examine three choices they make, the retrieval structure, the PIR beneath it and the scorer, and their costs.

\subsection{PR Protocols with Retrieval Structures Chosen on ANN Recall and Private Cost}
Tiptoe~\cite{henzinger2023private}, PIR-RAG~\cite{wang2025pir}, RAGtime-PIANO~\cite{januszewicz2026ragtime} and PACMANN~\cite{zhou2025pacmann} fix their retrieval structure on the trade-off between the ANNS recall and the cost of executing it privately with HE or PIR.
Tiptoe and PIR-RAG score only the single nearest cluster, and this choice bounds the quality they can reach: a document outside that cluster is never scored (Tiptoe duplicates 20\% of its documents into two clusters to soften this).
Moreover, PIR-RAG fetches the original documents of the nearest cluster rather than their embeddings to reduce its PIR cost by avoiding an additional round that fetches the documents' embeddings.
Without the embeddings, however, the client must then run a full forward pass of the bi-encoder over every document in the cluster before ranking them, which is slow and grows with the cluster size.
RAGtime-PIANO scores $p$ clusters, which raises quality, but fetches every embedding of those clusters as a full-precision record, so its PIR communication grows with the plaintext it requests.
PACMANN walks a proximity graph: each step's PIR query depends on the vectors returned by the previous one, so the queries of different steps cannot be batched, and every step costs a network round, 20 rounds on a 3M corpus and 32 on a 100M corpus to reach 90\% of the quality of non-private ANNS.
The rounds return only indices, so a further PIR fetches the documents.
Because these structures are fixed for the recall of ANNS, attaching a cross-encoder to them afterwards does not reach \ours{}.
A cross-encoder cannot recover a relevant document that the structure never fetched: with the same cross-encoder as \ours{} reranking their own candidates, Tiptoe and PACMANN remain below \ours{} on every corpus we ran (Section~\ref{sec:comparison_previous}).
Moreover, since the cross-encoder decides the final order, fetching the embeddings at full precision before it spends far more PIR cost than quantized embeddings for little gain in retrieval quality (Sections~\ref{sec:recall_quality} and~\ref{sec:breakdown}).

\subsection{PR Protocols Using Term-Based Retrieval}
Coeus~\cite{ahmad2021coeus} and PILLAR~\cite{nguyen2026pillar} use term-based methods.
Coeus~\cite{ahmad2021coeus} scores every document over a dictionary of 65{,}536 tf-idf keywords, so its vectors have far higher dimension than bi-encoder embeddings, its client downloads a score per document, and tf-idf underperforms a bi-encoder in retrieval quality~\cite{henzinger2023private}.
PILLAR selects candidates with BM25~\cite{robertson2009probabilistic} and then reranks them by the similarity of their embedding vectors, so it uses two scorers.

None of the protocols in Table~\ref{tab:previous} adopts a stronger scorer such as a cross-encoder or late interaction: Coeus scores with tf-idf, and the others decide their final order by bi-encoder similarity.
Their retrieval quality therefore remains below that of state-of-the-art IR~\cite{santhanam2022colbertv2, sun2023chatgpt, sourty2026denseon}.

\subsection{Client-Preprocessing PIR}
\label{sec:client_pir}
PACMANN, RAGtime-PIANO and PILLAR build on client-\hspace{0pt}preprocessing PIR such as Piano~\cite{zhou2024piano}. A Piano client must stream the whole PIR database before it can search, so the first search of PACMANN and PILLAR transfers 2.3 to 18.7\,GiB on NQ and MS~MARCO, and the client then keeps a hint of 0.5 to 49\,GiB. It streams the database again whenever its queries have consumed the hint, every 41 searches for PACMANN on NQ and every 82 on MS~MARCO. When the corpus changes, every client must receive the change and repair or rebuild its hint. A provider that does not release its corpus cannot stream it to every client. Where it does, a client that receives and keeps this much does not need PIR for the first stage at all: the entire 2-bit index of \ours{} takes 0.61\,GiB on NQ and 2.01\,GiB on MS~MARCO, 1.2 and 2.0 times PACMANN's hint and a fraction of PILLAR's, and a client that holds it scans it locally (Section~\ref{sec:breakdown}). Our setting thus excludes client-preprocessing PIR, and we cost PACMANN and PILLAR on the hintless PIR that \ours{} uses. There, a search of PACMANN costs 2.8 to 5.2 times the communication of \ours{} and 1.0 to 2.5 times its server computation on the seven text corpora, and a search of PILLAR 13.8 to 31.7 and 5.1 to 14.5 times (Section~\ref{sec:comparison_previous}). The supplement reports their costs as designed and examines RAGtime-PIANO (Section~\ref{sec:supp_ragtime}).

\begin{table}[t]
\centering
\caption{Comparison of previous private retrieval protocols with \ours{}.
Scored per query: what a query is scored against; \ours{} scores $p$ clusters with the SAQ estimator, then $R$ documents with the cross-encoder.
Scorer: $\mathsf{tf\mathrm{-}idf}$ denotes the tf-idf scorer, $\mathsf{BM25}$ the BM25 scorer, $\mathsf{bi}$ a bi-encoder, and $\mathsf{cross}$ a cross-encoder.
$\bigcirc$: query privacy in Definition~\ref{def:query-privacy}; $\triangle$: differential privacy.}

\label{tab:previous}
\renewcommand{\arraystretch}{1.1}
\setlength{\tabcolsep}{2.5pt}
\footnotesize
\resizebox{\columnwidth}{!}{%
\begin{tabular}{l|lccc}
\hline
Protocol & Scored per query & Scorer & Rounds & Privacy \\
\hline
Wally~\cite{asi2024wally}     & 1 cluster & $\mathsf{bi}$ & 2 & $\triangle$ \\
RemoteRAG~\cite{cheng2025remoterag} & DP candidate set & $\mathsf{bi}$ & 2 & $\triangle$ \\
Coeus~\cite{ahmad2021coeus}     & all documents & $\mathsf{tf\mathrm{-}idf}$ & 3 & $\bigcirc$ \\
Tiptoe~\cite{henzinger2023private}    & 1 cluster & $\mathsf{bi}$ & 2 & $\bigcirc$ \\
PACMANN~\cite{zhou2025pacmann}   & $\ell$-hop graph walk & $\mathsf{bi}$ & $\ell + 1$ & $\bigcirc$ \\
PIR-RAG~\cite{wang2025pir}   & 1 cluster & $\mathsf{bi}$ & $1$ & $\bigcirc$ \\
RAGtime-PIANO~\cite{januszewicz2026ragtime}   & $p$ clusters & $\mathsf{bi}$ & $3$ & $\bigcirc$ \\
PILLAR~\cite{nguyen2026pillar}   & $h$-level tree $\rightarrow$ leaf documents & $\mathsf{BM25}$, $\mathsf{bi}$ & $h + 2$ & $\bigcirc$ \\
\hline
\textbf{\ours{}}     & $p$ clusters $\rightarrow$ $R$ documents & $\mathsf{bi}$, $\mathsf{cross}$ & $2$ & $\bigcirc$ \\
\hline
\end{tabular}}
\end{table}

\section{Our Method}
\label{sec:ours}
We present \ours{}, a PR protocol whose two scorers are chosen together and applied in sequence: a bi-encoder selects candidates, and a cross-encoder reranks them.
This section explains each design choice and then gives the full protocol.
\ours{}, like PACMANN, RAGtime-PIANO and PILLAR, scores on the client and makes every fetch by PIR.
We first determine which PIR scheme it uses.

\subsection{Selecting the PIR Scheme}
Practical state-of-the-art single-server PIR schemes rely on preprocessing and differ in which party performs it.
Server-preprocessing schemes have the server preprocess its own database~\cite{mahdavi2026inspire}, whereas client-preprocessing schemes have the client stream the entire database once and preprocess it into a local hint~\cite{zhou2024piano}.
Client-preprocessing schemes are efficient, with the server's computation sublinear in the PIR database size $n$, but they do not fit our scenario.
The client has to stream the whole database before its first search and store the hint, a burden for a personal user.
It has to repeat the preprocessing once a fixed budget of queries has consumed the hint, and whenever the corpus changes, every client has to receive the change and repair or rebuild its hint (Section~\ref{sec:client_pir}).
With server-side preprocessing, the server alone re-preprocesses the affected buckets in periodic batches (Section~\ref{sec:breakdown}).
We therefore use hintless server-preprocessing PIR; both stages use PBC (Section~\ref{sec:batchpir}).

In the hintless server-preprocessing schemes we consider, both the answer the client downloads and the server's work grow with the size of the records in the PIR database.
We therefore look for ways to reduce $\mathsf{size}(\mathsf{DB_{PIR}})$.
The document database $\mathsf{DB}$ to be returned cannot be altered, so we instead reduce $\mathsf{size}(\mathsf{DB}')$, the vector database produced by the first-stage bi-encoder.

\subsection{Utilizing Quantization-Based ANNS}
To reduce $\mathsf{size}(\mathsf{DB}')$, we employ quantization-based ANNS.
Many quantization-based ANNS use the codes only to shortlist: it recomputes the similarity of the top-scoring documents from the exact vectors and ranks on those.
Under PIR that step would need a second query over the full-precision $\mathsf{DB}'$, which is the fetch we quantize to avoid.
We therefore need a quantization accurate enough to select candidates from the codes alone without an exact vector.

\ours{} adopts SAQ~\cite{li2026saq}, a state-of-the-art quantization-based ANNS method.
Its estimator, inherited from RaBitQ~\cite{gao2024rabitq, gao2025practical}, applies a random orthogonal projection to the vectors and estimates their inner product with a theoretical error bound.
SAQ further projects the vectors with principal component analysis (PCA) and spends more bits on the dimensions with higher variance, which lowers the approximation error at the same bit budget.
It thus attains competitive ANN recall without the exact vectors.

\subsection{\ours{}}
We present \ours{} in Fig.~\ref{fig:protocol}: a setup phase and two stages. The first stage fetches the quantized records of the $p$ clusters nearest the query by batch PIR and keeps the $R > K$ candidates with the largest $\mathsf{Esti}$ scores. The second stage fetches those $R$ documents by batch PIR and ranks them with the cross-encoder, returning the top $K$.
\begin{figure*}[t]
\fbox{%
\parbox{\dimexpr\linewidth-2\fboxsep-2\fboxrule-2pt\relax}{
\textbf{Parameters}: $\mathcal{C}$ and $\mathcal{S}$ denote the client and the server. $\mathcal{C}$ runs the protocol for at most $Q$ queries. $\mathsf{Embed}$ denotes the bi-encoder, $\mathsf{Cross}$ the cross-encoder, $\mathsf{Quant}$ the SAQ quantizer, and $\mathsf{Esti}$ its cosine-similarity estimator. 
$\lambda$ denotes the security parameter, $L$ the number of clusters, $c$ the capacity of a cluster record, $p$ the number of clusters the client retrieves, $R$ the number of candidates, $K$ the number of documents the client outputs, and $m$ the code length of a quantized vector.

\vspace{5pt}
\textbf{Setup}:
\begin{itemize}
    \item $\mathcal{S}$ embeds its database as $\mathsf{DB}' \gets \mathsf{Embed}(\mathsf{DB})$, forms $L$ clusters of at most $c$ vectors, and computes centroids $\{\mathbf{c}_i\}_{i \in [L]}$.
    \item $\mathcal{S}$ quantizes each vector against the centroid of its cluster as $(\mathsf{params}, \mathsf{DB}'') \gets \mathsf{Quant}(\mathsf{DB}', \{\mathbf{c}_i\}_{i \in [L]})$, where every code has $m$ bits. For each cluster, $\mathcal{S}$ concatenates its codes and pads to $cm$ bits, giving $\overline{\mathsf{DB}} \in \{0,1\}^{L \times cm}$.
    \item $\mathcal{S}$ runs $(\mathsf{pp}_1, \widehat{\mathsf{DB}}_1) \gets \mathsf{BatchPIR.Setup}(1^\lambda, \overline{\mathsf{DB}},p)$ and $(\mathsf{pp}_2, \widehat{\mathsf{DB}}_2) \gets \mathsf{BatchPIR.Setup}(1^\lambda, \mathsf{DB},R)$.
    \item $\mathcal{S}$ sends $\mathsf{pp}_1$, $\mathsf{pp}_2$, and $\mathsf{params}$ to $\mathcal{C}$.
\end{itemize}

\textbf{Stage 1 (Candidate Selection)}:
\begin{itemize}
    \item $\mathcal{C}$ computes
    $\mathbf{q} \gets \mathsf{Embed}(\mathsf{query})$ and selects indices $I_1 \in [L]^p$ of the $p$ centroids nearest to $\mathbf{q}$ by cosine similarity.
    \item $\mathcal{C}$ runs $(\mathsf{q}_{1}, \mathsf{s}_{1}) \gets \mathsf{BatchPIR.Query}(\mathsf{pp}_1, I_1)$ and sends $\mathsf{q}_{1}$ to $\mathcal{S}$.
    \item $\mathcal{S}$ runs $\mathsf{a}_{1} \gets \mathsf{BatchPIR.Answer}(\mathsf{pp}_1, \widehat{\mathsf{DB}}_1, \mathsf{q}_{1})$ and returns $\mathsf{a}_{1}$ to $\mathcal{C}$.
    \item $\mathcal{C}$ runs $\mathsf{BatchPIR.Recon}(\mathsf{pp}_1, \mathsf{s}_{1}, \mathsf{a}_{1})$ and parses it into the codes $\{\mathbf{d}_j\}_j$ of the vectors in the $p$ fetched clusters.
    $\mathcal{C}$ computes $\mathsf{Esti}(\mathsf{params}, \mathbf{q}, \mathbf{d}_j)$ for each $j$ and selects the index sequence $I_2 \in [N]^R$ of the $R$ largest similarities.
\end{itemize}

\textbf{Stage 2 (Reranking)}:
\begin{itemize}
    \item $\mathcal{C}$ runs $(\mathsf{q}_{2}, \mathsf{s}_{2}) \gets \mathsf{BatchPIR.Query}(\mathsf{pp}_2, I_2)$ and sends $\mathsf{q}_{2}$ to $\mathcal{S}$.
    \item $\mathcal{S}$ runs $\mathsf{a}_{2} \gets \mathsf{BatchPIR.Answer}(\mathsf{pp}_2, \widehat{\mathsf{DB}}_2, \mathsf{q}_{2})$ and returns $\mathsf{a}_{2}$ to $\mathcal{C}$.
    \item $\mathcal{C}$ runs $(\mathsf{doc}_1,\dots,\mathsf{doc}_R) \gets \mathsf{BatchPIR.Recon}(\mathsf{pp}_2, \mathsf{s}_{2}, \mathsf{a}_{2})$.
    \item $\mathcal{C}$ computes $\mathsf{Cross}(\mathsf{query}, \mathsf{doc}_j)$ for each $j \in [R]$ and outputs the $K$ documents with the largest scores.
\end{itemize}
}}
\Description{Pseudocode of the \ours{} protocol: a setup phase, a first stage and a second stage.}
\caption{The \ours{} protocol}
\label{fig:protocol}
\end{figure*}

The figure leaves three decisions implicit.

\emph{Records Have a Fixed Capacity.}
A batch PIR answer must not depend on which records were fetched, so every cluster record has the same length.
The plain way is to pad every cluster to the largest one, which would make the padded cluster database 4.0--7.2 times its unpadded size on our six corpora.
The alternative is to balance the clustering itself, with balanced $k$-means~\cite{malinen2014balanced} or the capacity-constrained posting lists of SPANN~\cite{chen2021spann}.
We take a simpler approach: the centroids come from plain $k$-means, and each document is assigned to the nearest cluster with room among its 64 nearest centroids under a capacity $c = \lceil 1.5N/L \rceil$ (Section~\ref{sec:setup}).
The padded cluster database is then 1.5 times the original rather than 4.0--7.2 times; 5.0--8.7\% of the documents leave their nearest centroid, and the final nDCG@10 moves by at most 0.25 points against the unconstrained assignment at the same $p$ and $R$ on all six corpora.
The factor 1.5 is a choice, not an optimum.
It bounds the capacity-padded cluster database at $1.5N$ slots for $N$ documents, and a balanced clustering could decrease that factor, at the price of re-clustering.

\emph{Batch Sizes Are Public.}
The client issues one PIR query for each of the $\lceil 1.5p\rceil$ and $\lceil 1.5R\rceil$ buckets, with dummy queries where the batching leaves a bucket empty or an index unassigned (Section~\ref{sec:batchpir}), so the number and the sizes of its messages do not depend on the query; the proof of Section~\ref{sec:security_proof} rests on this.

\emph{Codes Carry Document Indices.}
Stage 1 must select $I_2 \in [N]^R$, the documents to fetch in the second stage, so each code stores its document's index; the cluster is implicit in the record.

The communication and computation costs of \ours{} depend on $L$, $p$, $R$ and the code length $m$; Section~\ref{sec:recall_quality} chooses $p$, $R$ and the bit budget by final retrieval quality.

\subsection{Security Proof of \ours{}}
\label{sec:security_proof}
We sketch a proof that the protocol in Fig.~\ref{fig:protocol} is query private under Definition~\ref{def:query-privacy}.
The only messages the client sends to the server are the one batch PIR query of Stage~1 and the one batch PIR query of Stage~2, and their batch sizes are fixed by the protocol parameters rather than by the $\mathsf{query}$.
The number of messages is independent of whether the batching succeeds, because on a failure the client queries dummies in the buckets of the indices it could not place.
The simulator therefore runs $\mathsf{BatchPIR.Query}$ on a fixed index sequence for each stage.
By the $Q_{\mathsf{BatchPIR}}$-query security of Definition~\ref{def:pir}, a batch PIR query generated for one index sequence is computationally indistinguishable from one generated for any other, so the two views are indistinguishable; the full proof appears in the supplementary material.
Correctness needs no cryptography: unless a batching fails, a search returns what the plaintext pipeline of Fig.~\ref{fig:protocol} returns on the same inputs, so it does with probability at least $1-(\delta_1+\delta_2)$ per search and $1-Q(\delta_1+\delta_2)$ over $Q$ searches, where $\delta_1$ and $\delta_2$ are the two stages' batching failure probabilities.

\subsection{Comparison with Late Interaction}
\label{sec:late_interaction}
A cross-encoder scores a query-document pair with a full forward pass, so ranking $R$ candidates costs $R$ forward passes.
This cost is what late interaction was proposed to avoid~\cite{khattab2020colbert}: like a bi-encoder, a late-interaction model represents documents as vectors offline, so no forward pass over a document is needed at query time.
Unlike a bi-encoder, it produces one vector per token rather than one per document and computes the score of a query-document pair from the query and document token vectors.

To justify our choice of a cross-encoder, we build a baseline PR protocol that scores with ColBERTv2~\cite{santhanam2022colbertv2}, a late-interaction model, and compare it with \ours{}.
The protocol follows the retrieval procedure of ColBERTv2 and makes every fetch by batch PIR.
The client issues a first batch PIR for the quantized vectors assigned to the clusters nearest to its query token vectors and selects $R$ candidates.
It then issues a second batch PIR for all token vectors of those candidates, scores them, and a third batch PIR for the top-$K$ documents it returns.
The supplement gives the full protocol.

A late-interaction model stores one vector per document token, so its PIR database is several times a bi-encoder's even under the residual compression of ColBERTv2, and a linear-time server-preprocessing PIR pays that size on every search; a cross-encoder leaves the PIR database unchanged and spends client computation instead.
Section~\ref{sec:comparison_late_interaction} compares quality and communication, and Section~\ref{sec:breakdown} measures the client computation.

\section{Evaluation}
\label{sec:eval}
\subsection{Experimental Setup}
\label{sec:setup}

\emph{Experimental environment.}
All experiments run on one server with two Intel Xeon Gold 6448H processors (32 physical cores each), 512\,GiB of RAM and Ubuntu 24.04. PIR and client-component timings are measured on CPU.
For PIR, we use the public implementation of InsPIRe~\cite{mahdavi2026inspire}\footnote{\url{https://github.com/google/private-membership/tree/main/research/InsPIRe}}, the hintless server-preprocessing scheme described in Section~\ref{sec:ours}. 
We adopt the lattice parameters selected by its authors for 128-bit security level, as estimated using the lattice estimator: ring dimension $2^{11}$, ciphertext modulus $\approx 2^{56}$, and plaintext modulus 65{,}535.
We change only its command-line driver, which reuses packing tables across calls and encodes, checks and times each request; every request carries fresh keys. 
For PIR measurements, the client and server run as separate processes on the same physical server, connected by a local socket, so the measured runtimes include serialization overhead but exclude network transmission time.
For quantization, we use the public implementation of SAQ~\cite{li2026saq}\footnote{\url{https://github.com/howarlii/SAQ}} with a one-line correction, without which it stores no code for a dimension segment allotted exactly one bit.
The supplement details both changes.

\emph{Data.}
We use the six BEIR~\cite{thakur2021beir} corpora that are publicly available and hold more than one million documents: NQ~\cite{kwiatkowski2019natural}, HotpotQA~\cite{yang2018hotpotqa}, MS~MARCO~\cite{nguyen2016msmarco}, FEVER~\cite{thorne2018fever}, Climate-FEVER~\cite{diggelmann2020climatefever}, and DBpedia-Entity~\cite{hasibi2017dbpedia}. Their corpus sizes are reported in Table~\ref{tab:eval_quality}. In Section~\ref{sec:comparison_previous}, we further evaluate \ours{} on MIRACL~\cite{zhang2023miracl}, comprising 32{,}893{,}221 English Wikipedia passages, and two cross-modal retrieval workloads. The first is image-to-text retrieval, which uses InfoSeek~\cite{chen2023infoseek} image queries to retrieve Wikipedia articles from Wiki6M~\cite{hu2023oven}, a knowledge base of 6{,}084{,}491 articles. Each article is represented by the first 2 KiB of its title and text, and each query has one relevant article corresponding to its annotated entity. The second is the text-to-image task of the TREC 2023 AToMiC track~\cite{yang2023atomic}, for which we evaluate 74 NIST-judged queries over 11{,}019{,}202 images. Each query consists of a Wikipedia page title, section title, and section text, with relevance judgments on three levels.

For the six BEIR corpora, unless stated otherwise, we use 400 queries per corpus, selected from the supplied relevance judgments (development judgments for MS~MARCO). Specifically, we sort the $N_q$ labeled query identifiers as strings and select those at positions $\lfloor jN_q/400\rfloor$ for $j=0,\ldots,399$. For DBpedia, the evaluation split contains exactly 400 queries, so we use all of them. We use these 400-query subsets to select retrieval parameters and compare \ours{} with existing PR protocols. We then evaluate \ours{} on all queries of each corpus using the selected parameters.
MIRACL uses all 799 development queries and Wiki6M 400 test images. Every measurement involving randomness (clustering, assignment, quantization, baseline runs, and late-interaction index builds) is repeated three times, and we report the mean.

\begin{table}[!t]
\centering\footnotesize
\setlength{\tabcolsep}{2.5pt}
\caption{Final nDCG@10 ($\times100$) at the selected $p$ and $R=32$, 400 queries per corpus (MIRACL: 799).}
\label{tab:eval_quality}
\begin{tabular}{@{}lrr rr rrr@{}}
\toprule
 & & & \multicolumn{2}{c}{Without CE} & \multicolumn{3}{c}{With CE} \\ \cmidrule(lr){4-5}\cmidrule(l){6-8} Corpus & $N$ & $p$ & Exhaustive & Estimator & FP32 & SAQ1 & SAQ2 \\
\midrule
NQ & 2.68M & 128 & 57.81 & 53.97 & 61.28 & 60.54 & 61.24 \\
HotpotQA & 5.23M & 128 & 75.00 & 70.05 & 76.56 & 75.73 & 76.31 \\
MS MARCO & 8.84M & 64 & 44.21 & 41.58 & 41.47 & 40.11 & 41.49 \\
FEVER & 5.42M & 128 & 90.94 & 87.55 & 89.41 & 89.33 & 89.33 \\
Climate-FEVER & 5.42M & 64 & 36.78 & 36.65 & 40.53 & 40.26 & 40.20 \\
DBpedia & 4.64M & 128 & 44.55 & 40.65 & 42.79 & 42.80 & 42.81 \\
MIRACL & 32.89M & 128 & 54.50 & 49.32 & 54.54 & 54.00 & 54.39 \\
\bottomrule
\end{tabular}

\end{table}

\emph{Models.}
For text retrieval, we use DenseOn~\cite{sourty2026denseon} as the bi-encoder and \texttt{ettin-reranker-17m-v1}~\cite{aarsen2026ettinreranker} as the cross-encoder. DenseOn is a 149M-parameter ModernBERT model that outputs normalized 768-dimensional vectors. Both models run at 32-bit floating-point precision (FP32). Both were trained on data from NQ, HotpotQA, MS~MARCO and FEVER~\cite{sourty2026denseon,ettinTrainingData}, so their scores on these four corpora are in-domain and should not be compared with those on Climate-FEVER and DBpedia, which neither model saw. Comparisons between systems on the same corpus are unaffected, because every adaptation uses the same two models as \ours{}. The cross-encoder scores the first 2\,KiB of each document returned by Stage~2, truncated at a character boundary. For both cross-modal tasks, we use jina-clip-v2~\cite{koukounas2024jinaclipv2} to encode queries, articles, and images into 768-dimensional embeddings and jina-reranker-m0~\cite{jina2025rerankerm0} to rerank.

\emph{Metrics.}
We measure retrieval quality with MRR@$K$ and nDCG@$K$ at $K=10$ against the relevance judgments, using each document's graded relevance label as its gain in nDCG.
Both metrics are averaged over queries and multiplied by 100. We use two recall metrics.
\emph{ANN recall@$K$}, written recall@$K$, is the fraction of the exact top-$K$ nearest neighbors that appear among the top $K$ returned by the ANNS. \emph{Candidate recall@$R$}, written Crecall@$R$, is the fraction of a query's judged-relevant documents that appear among its $R$ candidates.
A document outside the $p$ clusters fetched in Stage~1 can be neither a candidate nor an output.
On AToMiC, whose judging pool our runs did not contribute to, we also report Judged@10, the share of a system's top 10 that has a NIST judgment, and the condensed nDCG$'$@10, which removes unjudged images before scoring~\cite{sakai2007alternatives}.

\emph{Clustering and representation.}
We use $L=4{,}096$ centroids, and $L=16{,}384$ on MIRACL so that a cluster holds about as many passages as on MS~MARCO, and limit each cluster's capacity to $c=\lceil 1.5N/L\rceil$ for corpus size $N$. Each document is assigned to the nearest non-full cluster among its 64 nearest centroids. Compared with unconstrained assignment, this capacity constraint changes nDCG@10 by $-0.25$ to $+0.06$ points across the six BEIR corpora when using FP32 embeddings. We denote SAQ with one and two bits per dimension as SAQ1 and SAQ2. Reported storage includes quantized embeddings and their estimator metadata (or FP32 embeddings), document identifiers, and padding to $c$ entries per cluster.

\emph{Baselines.}
We compare with Tiptoe~\cite{henzinger2023private}, PACMANN~\cite{zhou2025pacmann} and PILLAR~\cite{nguyen2026pillar}. A \emph{Released} row runs the public implementation with its released encoder and parameters, which the supplement lists. PILLAR's released code sends a query-dependent number of PIR requests, so all its rows come from our re-implementation of the Tree configuration C3 of its paper; its \emph{Released} row keeps its MiniLM encoder but not its batch PIR, which drops the lookups beyond two per partition. An adaptation keeps the protocol's transform, retrieval structure and scorer but takes our embeddings, the same vectors as \ours{}, and a + CE row reranks the system's own top 32 documents with the same cross-encoder as \ours{}. Each baseline follows its released configuration, including its reduction to 192 dimensions (our ablation at 768 dimensions: supplementary Table~\ref{tab:supp_768}). PACMANN and PILLAR are costed, not run, on InsPIRe with the same PBC batching as \ours{} (Section~\ref{sec:client_pir}). For PILLAR we keep its Tree structure: its Bin structure needs only five bucket queries in the first stage, but its PIR database stores the embeddings of 2{,}500 documents for each of $10^6$ keyword bins, about 300 times the PIR database of \ours{} on NQ, and its nDCG@10 is 2.4 to 34 points below that of \ours{}. Every row keeps its NQ parameters on all workloads, except that Tiptoe's cluster count grows with the corpus. All three protocols return document identifiers, so every baseline row also pays the same $K=10$ InsPIRe document round, 8.14 to 19.57\,MiB, and a + CE row pays the $R=32$ round of \ours{} instead, 20.06 to 38.06\,MiB: 12 to 18\,MiB more per search for every baseline, and from 7 fewer to 29 more server core-seconds.

\begin{figure*}[t]
\centering
\includegraphics[width=0.98\textwidth]{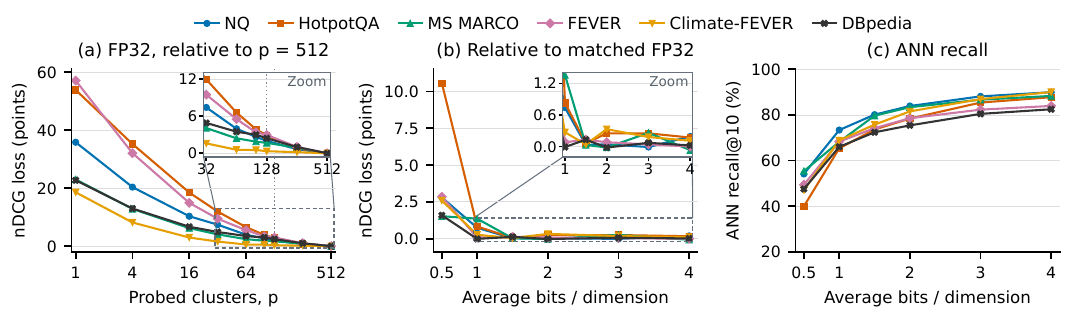}
\Description{Three panels over the six corpora: (a) the nDCG@10 lost by fetching fewer than 512 clusters, (b) the nDCG@10 lost by SAQ against FP32 at the selected number of clusters, and (c) the ANN recall@10 of the SAQ first stage.}
\caption{(a) FP32 nDCG@10 at $p=512$ minus that at each $p$; dotted line: cap $p=128$. (b) FP32 minus SAQ nDCG@10 at the selected $p$. (c) ANN recall@10 of the SAQ first stage against exhaustive FP32 search. $R=32$, 400 queries per corpus.}
\label{fig:eval_sweeps}
\end{figure*}

\subsection{Retrieval Structure Selection}
\label{sec:recall_quality}
\label{sec:operating_point}

\emph{Fetching more clusters increases retrieval quality, but with sharply diminishing returns.}
A reranker can only order the candidates selected in Stage~1. With FP32 embedding vectors and the fixed number of candidates $R=32$, raising the number of clusters $p$ from 1 to 128 improves nDCG@10 from 27.43 to 61.28 on NQ and from 25.57 to 76.56 on HotpotQA. These improvements result only from retrieving more clusters. However, the gains diminish as $p$ increases, as shown in Fig.~\ref{fig:eval_sweeps}: on NQ, doubling $p$ from 64 to 128, from 128 to 256 and from 256 to 512 improves nDCG@10 by only 1.97, 1.33 and 0.67 points, respectively.
We therefore cap $p \le 128$ to balance retrieval quality and cost. Within this range, we take the smallest tested $p$ for which MRR and nDCG@10 are within 0.5 points of their best values, based on the first clustering seed. This yields $p=128$ on NQ, HotpotQA, FEVER and DBpedia, $p=64$ on MS~MARCO and Climate-FEVER. By the same rule we select $p=128$ on MIRACL, on 400 of its training queries, and $p=64$ on Wiki6M, on 400 development images disjoint from the test images (144 of the 243 test entities also appear among them); on AToMiC we report $p=64$ and $p=128$. The 0.5-point tolerance is our choice; without the cap, every corpus selects a larger $p$
(supplementary Table~\ref{tab:supp_sweeps_all}).

\emph{Reranking more candidates does not increase retrieval quality.}
At $p=128$ with SAQ2, increasing $R$ from 32 to 256 lowers nDCG@10 on five of six corpora (supplementary Table~\ref{tab:eval_followup_quality}). HotpotQA is the only exception, gaining 2.65 points of nDCG@10 at $R=256$. 
We thus select $R=32$ for all corpora, accepting the lower nDCG@10 on HotpotQA in exchange for retrieving eight times fewer candidate documents and scoring eight times fewer pairs.

\begin{table*}[!t]
\centering\footnotesize
\setlength{\tabcolsep}{1.6pt}
\setlength{\aboverulesep}{0pt}\setlength{\belowrulesep}{0pt}\renewcommand{\arraystretch}{1.15}
\caption{Retrieval quality ($\times100$, means of three runs); text corpora in order of size. A + CE row reranks the row above and shares its Crecall@32. $^\dagger$Our re-implementation. Bold: best per column.}
\label{tab:eval_headline}
\newcolumntype{G}{!{\hspace{3pt}}}\newcolumntype{V}{!{\hspace{2pt}\vrule width\arrayrulewidth\hspace{2pt}}}
\begin{tabular}{@{}lVrrGrrGrrGrrGrrGrrGrrVrrVrr@{}}
\toprule
Query $\to$ output & \multicolumn{14}{cV}{Text $\to$ text} & \multicolumn{2}{cV}{Image $\to$ text} & \multicolumn{2}{c}{Text $\to$ image} \\
\cmidrule{2-15}\cmidrule{16-17}\cmidrule{18-19}
Dataset & \multicolumn{2}{cG}{NQ} & \multicolumn{2}{cG}{DBpedia} & \multicolumn{2}{cG}{HotpotQA} & \multicolumn{2}{cG}{FEVER} & \multicolumn{2}{cG}{C-FEVER} & \multicolumn{2}{cG}{MS~MARCO} & \multicolumn{2}{cV}{MIRACL} & \multicolumn{2}{cV}{Wiki6M} & \multicolumn{2}{c}{AToMiC} \\
$N$ (millions) & \multicolumn{2}{cG}{2.68} & \multicolumn{2}{cG}{4.64} & \multicolumn{2}{cG}{5.23} & \multicolumn{2}{cG}{5.42} & \multicolumn{2}{cG}{5.42} & \multicolumn{2}{cG}{8.84} & \multicolumn{2}{cV}{32.89} & \multicolumn{2}{cV}{6.08} & \multicolumn{2}{c}{11.02} \\
\cmidrule(r){2-3}\cmidrule(lr){4-5}\cmidrule(lr){6-7}\cmidrule(lr){8-9}\cmidrule(lr){10-11}\cmidrule(lr){12-13}\cmidrule(l){14-15}\cmidrule{16-17}\cmidrule{18-19}
System & nDCG & Crec. & nDCG & Crec. & nDCG & Crec. & nDCG & Crec. & nDCG & Crec. & nDCG & Crec. & nDCG & Crec. & nDCG & Crec. & nDCG & Crec. \\
\midrule
\emph{Released} &  &  &  &  &  &  &  &  &  &  &  &  &  &  &  &  &  &  \\
Tiptoe~\cite{henzinger2023private} & 17.28 & 31.29 & 14.15 & 10.45 & 14.21 & 16.08 & 16.33 & 20.51 & 7.13 & 13.48 & 14.56 & 32.25 & 14.08 & 22.18 & n/a & n/a & n/a & n/a \\
PACMANN~\cite{zhou2025pacmann} & 27.71 & 54.31 & 24.57 & 22.15 & 11.42 & 16.12 & 12.75 & 24.39 & 7.17 & 16.84 & 25.05 & 54.38 & 18.95 & 35.10 & n/a & n/a & n/a & n/a \\
PILLAR$^\dagger$~\cite{nguyen2026pillar} & 39.09 & 68.33 & 30.38 & 26.71 & 42.49 & 48.08 & 61.92 & 83.31 & 16.90 & 28.83 & 36.79 & 69.50 & 35.24 & 56.54 & n/a & n/a & n/a & n/a \\
\midrule
\emph{Our adaptations} &  &  &  &  &  &  &  &  &  &  &  &  &  &  &  &  &  &  \\
\cite{henzinger2023private} & 25.57 & \multirow{2}{*}{40.31} & 21.05 & \multirow{2}{*}{14.45} & 22.16 & \multirow{2}{*}{26.12} & 36.87 & \multirow{2}{*}{39.35} & 16.66 & \multirow{2}{*}{22.47} & 20.22 & \multirow{2}{*}{40.08} & 20.70 & \multirow{2}{*}{29.57} & 7.31 & \multirow{2}{*}{16.75} & 2.86 & \multirow{2}{*}{1.81} \\
\cite{henzinger2023private} + CE & 31.39 &  & 23.83 &  & 28.17 &  & 38.69 &  & 19.66 &  & 23.56 &  & 25.66 &  & 10.86 &  & 5.22 &  \\[2pt]
\cite{zhou2025pacmann} & 43.91 & \multirow{2}{*}{73.08} & 29.52 & \multirow{2}{*}{25.80} & 40.19 & \multirow{2}{*}{47.96} & 64.18 & \multirow{2}{*}{71.57} & 28.42 & \multirow{2}{*}{44.32} & 29.84 & \multirow{2}{*}{62.21} & 39.75 & \multirow{2}{*}{59.59} & 11.17 & \multirow{2}{*}{26.83} & 6.38 & \multirow{2}{*}{3.59} \\
\cite{zhou2025pacmann} + CE & 54.21 &  & 36.38 &  & 49.48 &  & 69.00 &  & 36.52 &  & 34.42 &  & 47.65 &  & 16.77 &  & 8.16 &  \\[2pt]
\cite{nguyen2026pillar} & 47.95 & \multirow{2}{*}{76.60} & 38.39 & \multirow{2}{*}{\textbf{35.31}} & 54.99 & \multirow{2}{*}{62.33} & 82.37 & \multirow{2}{*}{89.17} & 28.03 & \multirow{2}{*}{37.62} & 37.42 & \multirow{2}{*}{72.04} & 44.41 & \multirow{2}{*}{64.71} & n/a & \multirow{2}{*}{n/a} & 7.54 & \multirow{2}{*}{5.05} \\
\cite{nguyen2026pillar} + CE & 56.38 &  & \textbf{44.52} &  & 65.54 &  & 86.35 &  & 31.90 &  & 40.97 &  & 51.98 &  & n/a &  & 11.90 &  \\
\midrule
Ours SAQ1 & 60.54 & 81.35 & 42.80 & 34.10 & 75.73 & 75.50 & \textbf{89.33} & 92.92 & \textbf{40.26} & 51.48 & 40.11 & 72.42 & 54.00 & 70.63 & 21.62 & 34.08 & 13.47 & 5.80 \\
Ours SAQ2 & \textbf{61.24} & \textbf{84.04} & 42.81 & 34.97 & \textbf{76.31} & \textbf{76.79} & \textbf{89.33} & \textbf{93.07} & 40.20 & \textbf{52.74} & \textbf{41.49} & \textbf{75.75} & \textbf{54.39} & \textbf{72.29} & \textbf{22.11} & \textbf{34.42} & \textbf{13.56} & \textbf{6.21} \\
\bottomrule
\end{tabular}
\end{table*}

\emph{Retrieval quality does not track ANN recall.}
On NQ, raising the quantization bit width from one to four at fixed $p$ and $R$ increases ANN recall@10 from 73.40\% to 89.97\%, while nDCG@10 stays between 60.54 and 61.29. The other five corpora show the same pattern (Fig.~\ref{fig:eval_sweeps}).  Therefore, the quantization bit width should be chosen based on final retrieval quality and cost, rather than ANN recall, which is a quality metric of vector similarity search.

Table~\ref{tab:eval_quality} compares SAQ2 with FP32 at the same selected $p$ and $R$. Compared with FP32, SAQ2 loses at most 0.33 points of nDCG@10 and 0.62 points of MRR@10 (supplementary Table~\ref{tab:supp_mrr_ablation}), so two-bit quantization per dimension only slightly lowers retrieval quality. Below one bit per dimension, the loss grows: at 0.5 bits, nDCG@10 drops by 1.5--10.6 points on the six corpora (Fig.~\ref{fig:eval_sweeps}).

SAQ reduces Stage~1 storage: a SAQ2 entry takes 236--244 bytes with its identifier and metadata, against 3{,}076 for FP32, shrinking the padded cluster database 12.6--13.0 times (supplementary Table~\ref{tab:supp_storage}). Smaller records lower Stage~1 server computation and response size, not request size (supplementary Table~\ref{tab:eval_warm_pir}).

\emph{What the reranker contributes.}
With the retrieval structure selected above, the cross-encoder raises nDCG@10 by 1.78--7.27 points over the Stage~1 ranking alone on six corpora, and changes it by $-0.09$ points on MS~MARCO (supplementary Table~\ref{tab:supp_mrr_ablation}). On NQ, HotpotQA and Climate-FEVER, the reranked result also scores higher than exhaustive vector search, which returns the 10 nearest neighbors among all $N$ documents by FP32 DenseOn similarity, and lower on the other four (Table~\ref{tab:eval_quality}). On all 26{,}438 evaluation queries, with the same structure, SAQ2 loses at most 0.35 nDCG@10 points against FP32, the cross-encoder raises nDCG@10 on all six corpora (by 1.63 points on MS~MARCO), and removing the 400 queries used for selection changes SAQ2 by at most 0.80 points (supplementary Table~\ref{tab:eval_fullsplit}). The comparisons below use the 400-query subsets, on which the baselines were run.

\subsection{Comparison with Previous PR Protocols}
\label{sec:comparison_previous}

Table~\ref{tab:eval_headline} reports retrieval quality and Table~\ref{tab:eval_swap} cost. The \emph{Released} rows show each system as its authors released it, and the adaptations are the rows we compare with (Section~\ref{sec:setup}).

\emph{Released systems.}
Each released row lies below its adaptation on every text corpus. Our embeddings raise Tiptoe by 5.66 to 20.54 nDCG@10 points, PILLAR by 0.63 to 20.45 and, with the batching correction below, PACMANN by 4.79 to 51.43. We thus compare \ours{} with our adaptations. The released encoders take no images, so cross-modal workloads have no released row.

\begin{table}[!t]
\centering\footnotesize
\setlength{\tabcolsep}{3pt}
\caption{Cost per search: communication (MiB) and server computation (core-s). Adaptations without CE.}
\label{tab:eval_swap}
\begin{tabular}{@{}lrrrrrr@{}}
\toprule
 & \multicolumn{2}{c}{NQ} & \multicolumn{2}{c}{MS~MARCO} & \multicolumn{2}{c}{MIRACL} \\
\cmidrule(lr){2-3}\cmidrule(lr){4-5}\cmidrule(l){6-7}
System & MiB & core-s & MiB & core-s & MiB & core-s \\
\midrule
Tiptoe~\cite{henzinger2023private} & \textbf{48.93} & \textbf{21.0} & \textbf{52.87} & \textbf{37.2} & \textbf{61.31} & \textbf{102.1} \\
PACMANN~\cite{zhou2025pacmann} & 1{,}031.89 & 571.9 & 1{,}215.64 & 556.6 & 1{,}583.32 & 1{,}105.1 \\
PILLAR~\cite{nguyen2026pillar} & 6{,}151.39 & 3{,}291.5 & 6{,}338.24 & 3{,}442.6 & 7{,}250.04 & 3{,}861.0 \\
\midrule
Ours SAQ2 & 218.81 & 232.4 & 286.31 & 422.2 & 527.06 & 753.5 \\
\bottomrule
\end{tabular}
\end{table}

\emph{Quality and cost.}
\ours{} with SAQ2 has the highest nDCG@10 on eight of the nine workloads, by 0.52 to 10.77 points over the best baseline row. On DBpedia, PILLAR with the same cross-encoder scores 1.71 points higher (Table~\ref{tab:eval_headline}) at about 20 times the communication (6{,}228.66 against 319.31\,MiB). On no workload is any protocol both more accurate and cheaper than \ours{} (Table~\ref{tab:eval_swap}). Tiptoe is the cheap end and stays 8.34 to 50.64 points below. On the same PIR{,} PACMANN and PILLAR make 2{,}895 and 19{,}887 bucket queries per search on NQ where \ours{} makes 240, and a bucket query costs at least 0.31\,MiB and 0.15 server core-seconds whatever its size. PACMANN thus pays 2.8 to 5.2 times our communication and 1.0 to 2.5 times our server computation on the seven text corpora, and PILLAR 13.8 to 31.7 and 5.1 to 14.5 times (supplementary Table~\ref{tab:supp_swap_all}). \ours{} and Tiptoe each take two communication rounds, PACMANN 21. With SAQ1, \ours{} sends 158.06, 180.56 and 329.06\,MiB on the corpora of Table~\ref{tab:eval_swap} (supplementary Table~\ref{tab:supp_comm_all}).

\emph{The same reranker on each baseline's own candidates.}
PACMANN's released batching returns only 71.92\% of the records its walk requests on NQ with our embeddings; its adaptation receives every record it requests. Even with the cross-encoder on their own top 32, Tiptoe and PACMANN stay below \ours{} with SAQ2 on every workload, by 8.34 to 50.64 and 3.68 to 26.83 nDCG@10 points. PILLAR with the cross-encoder stays below on seven of its eight workloads, by 0.52 to 10.77 points, and leads on DBpedia by 1.71. The candidates explain the gaps: \ours{} has the highest Crecall@32 on every workload except DBpedia, where PILLAR's candidates hold 35.31 against our 34.97; elsewhere it is ahead of PACMANN by 2.62 to 28.83 points and of PILLAR by 1.16 to 15.12. The margin over PILLAR is narrowest on MS~MARCO and AToMiC, 0.52 and 1.66 points, where our Crecall@32 leads by 3.71 and 1.16, and widest on HotpotQA, 10.77, where it leads by 14.46. Climate-FEVER and DBpedia are the two text corpora outside the training data of DenseOn and Ettin, which every adaptation shares with \ours{}. A structure chosen without a reranker therefore limits the reranker it is later given, which is the claim of Section~\ref{sec:previous} as a measurement; what a retuned baseline could reach stays open.

\emph{Text queries over images.}
PILLAR's BM25 stage reads the images' caption fields, the only text in this corpus, which the other systems do not use. On average at most 46\% of a system's top 10 is judged, and nDCG@10 counts every unjudged image as not relevant, so Table~\ref{tab:eval_atomic} also reports nDCG$'$@10 and Judged@10. Under both measures, with or without the reranker, \ours{} at $p=128$ ranks above the three baselines and reaches 89.5 to 93.3\% of exhaustive search. PILLAR comes closest, 1.73 to 3.53 points below, then PACMANN, 4.08 to 6.81 below, and Tiptoe, 7.60 to 11.49 below. Fig.~\ref{fig:atomic_examples} shows two queries on which only our top image is relevant, in at least one build of every system (supplementary Fig.~\ref{fig:supp_atomic_examples} shows three more); such queries are a minority, as \ours{} and PILLAR each rank a relevant image first, in at least two of three builds, on 20 of the 74 queries. We report retrieval quality only on this corpus: its documents are images, and we did not size a Stage~2 to fetch them.

\subsection{Comparison with Private Late Interaction}
\label{sec:comparison_late_interaction}

We instantiate the protocol of Fig.~\ref{fig:protocol_late} around \texttt{colbert-ir/\allowbreak colbertv2.0}, with its native 1- and 2-bit codecs, two cluster probes per query token and a candidate budget of $R=8{,}192$, on the same queries; the supplement gives the remaining settings and the published BEIR values our runs reproduce~\cite{santhanam2022colbertv2}. The pipelines differ in pretraining as well as scorer, so Table~\ref{tab:eval_native} compares pipelines, not scorer families. The table lists ColBERTv2's published values first, then our runs at its released budget and at the smaller budget we chose. On the five corpora with a published value, our 2-bit runs at the released budget lie within 0.73 points of it, although the published values use all test queries. At the released budget \ours{} leads on four corpora and ColBERTv2 on MS~MARCO and DBpedia.

\suppressfloats[t]%
\begin{table}[t]
\centering\footnotesize
\setlength{\tabcolsep}{2.4pt}
\caption{Text-to-image retrieval on AToMiC ($\times100$, means of three runs). Own: the system's ranking; + CE: its top 32 reranked. Bold: best PR protocol.}
\label{tab:eval_atomic}
\begin{tabular}{@{}l rr rr rr r@{}}
\toprule
& \multicolumn{2}{c}{nDCG@10} & \multicolumn{2}{c}{nDCG$'$@10} & \multicolumn{2}{c}{Judged@10} & \\
\cmidrule(lr){2-3}\cmidrule(lr){4-5}\cmidrule(lr){6-7}
System & Own & + CE & Own & + CE & Own & + CE & Crec.@32 \\
\midrule
Exhaustive & 11.62 & 15.23 & 20.33 & 21.51 & 38.11 & 45.81 & 7.04 \\
Tiptoe & 2.86 & 5.22 & 7.79 & 8.58 & 13.60 & 17.16 & 1.81 \\
PACMANN & 6.38 & 8.16 & 12.21 & 13.26 & 24.59 & 29.23 & 3.59 \\
PILLAR & 7.54 & 11.90 & 15.40 & 16.71 & 20.05 & 26.98 & 5.05 \\
\ours{}, $p=64$ & 10.18 & 13.56 & 18.49 & 19.77 & 36.22 & 42.48 & 6.21 \\
\ours{}, $p=128$ & \textbf{10.46} & \textbf{13.63} & \textbf{18.93} & \textbf{20.07} & 36.40 & 42.97 & \textbf{6.33} \\
\bottomrule
\end{tabular}
\end{table}

\begin{table}[!htbp]
\centering\footnotesize
\setlength{\tabcolsep}{2.5pt}
\caption{Pipeline nDCG@10. \emph{Reported}: ColBERTv2's published BEIR values~\cite{santhanam2022colbertv2} on all test queries, none for MS~MARCO. CB1, CB2: its released checkpoint with 1- and 2-bit residuals in our private instantiation, 400 queries, at its released and at our candidate budget. \ours{}: SAQ2, $R=32$.}
\label{tab:eval_native}
\begin{tabular}{@{}lrrrrrr@{}}
\toprule
& & \multicolumn{2}{c}{Released} & \multicolumn{2}{c}{Ours} & \\
& & \multicolumn{2}{c}{$R=8{,}192$} & \multicolumn{2}{c}{$R=256$} & \\
\cmidrule(lr){3-4}\cmidrule(lr){5-6}
Corpus & Reported & CB1 & CB2 & CB1 & CB2 & \ours{} \\
\midrule
NQ & 56.2 & 54.58 & 56.35 & 54.18 & 56.25 & 61.24 \\
HotpotQA & 66.7 & 65.16 & 66.45 & 62.57 & 64.05 & 76.31 \\
MS~MARCO & -- & 44.24 & 44.83 & 43.04 & 43.92 & 41.49 \\
FEVER & 78.5 & 77.83 & 79.23 & 77.04 & 78.59 & 89.33 \\
Climate-FEVER & 17.6 & 16.89 & 18.12 & 17.06 & 18.12 & 40.20 \\
DBpedia & 44.6 & 43.37 & 44.33 & 41.01 & 42.31 & 42.81 \\
\bottomrule
\end{tabular}
\end{table}

\emph{Why a token-level index is expensive to read privately.}
ColBERTv2 keeps one vector per document \emph{token} where \ours{} keeps one per document, and the costs below all scale from that choice. After indexing, a document leaves 59.4 to 93.7 tokens behind, depending on the corpus. The index does not hold those token vectors directly: each token becomes the identifier of the centroid it was assigned to, plus a residual quantized to one or two bits per dimension. Counting only those two fields, and at the cheaper 1-bit setting, the result already occupies 3.24 to 5.12 times our whole capacity-padded SAQ2 cluster database (supplementary Table~\ref{tab:eval_native_storage}). The multiple moves with the residual width and our own bit budget, but a per-token index stays several times larger at every setting.

What a private system pays for is the bytes it reads rather than the bytes it stores, so we measured those as well. Our implementation keeps the token records of a cluster in fixed 64\,KiB pages and fetches a publicly fixed page count, not the count the query's own clusters need, which would itself reveal the query. Reading the token index costs 355.30\,MiB at one bit and 578.06 at two, against 198.75\,MiB for our own first stage, so 1.8 and 2.9 times. That figure does not move with the candidate budget, so it is the part that belongs to late interaction itself. The totals do move: at ColBERTv2's released budget of $R=8{,}192$ a search costs 4{,}299.44 and 4{,}666.20\,MiB against our 218.81, 20 and 21 times, but nearly all of the difference is fetching the 8{,}192 candidates.

That budget is far from our $R=32$, so we also measured a closer one, though 256 against 32 is still not matched. Dropping the 2-bit codec to 256 candidates, a point from its own sweep rather than its released setting, moves it by $-2.40$ to $0.00$ points and leaves us ahead on five corpora rather than four, so the ranking verdict holds at either budget. The cost is not: we rebuilt the layout at 256 and measured 528.44 and 755.70\,MiB, still 2.4 and 3.5 times ours, of which the token index is now 67 and 76\%. At 256 candidates we lead on five corpora under both codecs.

\emph{A late-interaction model of the same generation.}
ColBERTv2 predates our encoder, so part of that gap measures checkpoint age. LateOn is the multi-vector model released alongside DenseOn~\cite{sourty2026denseon}, which removes that confound, and we ran it on all six corpora (supplementary Table~\ref{tab:supp_lateon}). At two bits it ranks above \ours{} on FEVER and DBpedia, by 2.87 and 2.37 nDCG, below us on Climate-FEVER by 5.83, and within 1.5 points of us on NQ, HotpotQA and MS~MARCO. Climate-FEVER and FEVER are the same corpus and differ only in queries, so the query set decides that comparison, not the design. Volume decides in one direction everywhere: LateOn's 2-bit payload is 6.5 to 11.0 times our SAQ2 cluster database and its index 15.6 to 26.3 times. With a padded page layout built for it, a search on NQ at its default of eight cluster probes per token and $R=8{,}192$ costs 5{,}815.72\,MiB, 26.58 times our 218.81\,MiB (4{,}728.33\,MiB, 21.61 times, at two probes). Late interaction does not lose on ranking; the private cost of reading its first stage and candidates is what separates the designs.

\subsection{Client, Server and Communication Costs}
\label{sec:breakdown}

\emph{Communication by stage.}
PBC uses $\lceil1.5B\rceil$ equally padded buckets and queries each once with a real or dummy request, storing one copy where hash destinations coincide, so counts and sizes are public constants. NQ SAQ2 at $p=128,R=32$ issues 192 cluster and 48 text buckets accounting for 198.75 and 20.06\,MiB, at the per-bucket sizes of Table~\ref{tab:eval_cost}. The cluster stage is 90.8\% of the total, which is why $p$ is capped and $R$ is not the expensive parameter, and fresh keys contribute 22.50\,MiB, since we assume no key reuse from one search to the next. Climate-FEVER and FEVER share nearly the same corpus and cost 197.44 and 368.81\,MiB at $p=64$ and $p=128$.

\emph{Computation by party.}
A larger cross-encoder buys relevance without touching private access, since the candidates and texts are identical: on NQ, with the candidates of our first clustering seed, the 17M model reaches 61.65 and a 400M one 67.98, and the supplement gives the ladder. On four pinned cores, query embedding, selection and rotation, SAQ scoring and cross-encoding take 0.039, 0.010, 0.056 and 0.802\,s, or 0.906\,s in total before component rounding, excluding PIR, networking and one-time model loading.

Table~\ref{tab:eval_cost} measures InsPIRe~\cite{mahdavi2026inspire} on one real bucket per public shape and three targets, after one warmup; every response passed field and byte equality. Server evaluation of a bucket is effectively single-threaded, so the server column is about one core-second per cluster bucket. Summed over the fixed bucket counts, a search costs about 232 server core-seconds; with one worker per bucket, its latency is at least 1.53\,s, since the two stages run in sequence. The client spends 5.17\,s on four cores, or 1.24\,s when its keys are generated ahead of the query. On the same cores and the same PIR{,} PACMANN and PILLAR spend 572 and 3{,}292 server core-seconds per search on NQ (Table~\ref{tab:eval_swap}), and Tiptoe, on its own scheme, 0.12 online plus 10.72 of query-independent hint work. As designed on Piano, PACMANN spends 0.59: a hintless PIR costs every protocol server work that grows with its database. Supplementary Section~\ref{sec:supp_pir_timing} gives the components.

\emph{Client storage.}
No compared system holds a database-dependent PIR hint. The NQ client stores 568 and 64\,MiB of model weights and about 45\,MiB of public metadata, 678\,MiB in all before runtime buffers. Tiptoe's 1{,}098\,MiB SimplePIR hint is server-side. On Piano, PACMANN and PILLAR would keep hints of 0.52 and 4.55 to 30.92\,GiB on NQ (supplementary Table~\ref{tab:eval_comm}).

\emph{Downloading the index.}
A client can skip Stage~1 by downloading the 2-bit index once (236--244\,B per document: 0.61--2.01\,GiB on the six BEIR corpora and 7.47\,GiB on MIRACL), scanning it locally and fetching the top $R$ texts by PIR; on the six BEIR corpora, with the same cross-encoder, it ranks within 0.31 nDCG@10 points of exhaustive FP32 search.
\begin{table}[!t]
\centering\footnotesize
\setlength{\tabcolsep}{3pt}
\caption{NQ per-bucket means, four cores per party. \ours{} uses Clusters and Candidate documents; Final documents is the baselines' $K=10$ round. Client excludes server wait; Wall is the client-clock round; upload includes fresh keys.}
\label{tab:eval_cost}
\begin{tabular}{@{}lrrr@{}}
\toprule
Per-bucket quantity & Clusters & Candidate documents & Final documents \\
\midrule
Buckets/search & 192 & 48 & 15 \\
Client (s) & 0.138 & 0.103 & 0.110 \\
Server evaluation (s) & 1.088 & 0.421 & 0.575 \\
Wall (s) & 1.251 & 0.553 & 0.720 \\
Server preprocessing (s) & 267.15 & 73.49 & 85.82 \\
Upload (KiB) & 304 & 416 & 544 \\
Download (KiB) & 756 & 12 & 12 \\
\bottomrule
\end{tabular}
\end{table}
\begin{table}[!t]
\centering\footnotesize
\setlength{\tabcolsep}{4pt}
\caption{Searches after which one download of the 2-bit index costs less than the private first stage.}
\label{tab:eval_download}
\begin{tabular}{@{}lrrrr@{}}
\toprule
 & \multicolumn{2}{c}{NQ (index 0.61\,GiB)} & \multicolumn{2}{c}{MS~MARCO (2.01\,GiB)} \\
\cmidrule(lr){2-3}\cmidrule(l){4-5}
First stage & MiB/search & Searches & MiB/search & Searches \\
\midrule
Tiptoe~\cite{henzinger2023private} & 40.79 & 15.3 & 40.98 & 50.2 \\
PACMANN~\cite{zhou2025pacmann} & 1{,}023.75 & 0.6 & 1{,}203.75 & 1.7 \\
PILLAR~\cite{nguyen2026pillar} & 6{,}143.25 & 0.1 & 6{,}326.35 & 0.3 \\
\ours{}, $L=4{,}096$ & 198.75 & 3.1 & 260.25 & 7.9 \\
\ours{}, $N/L=540$, $p=256$ & -- & -- & 348 & 5.9 \\
\bottomrule
\end{tabular}
\end{table}
Table~\ref{tab:eval_download} divides the index size by each first stage's communication per search: on NQ and MS~MARCO, downloading becomes cheaper than every private first stage within 51 searches, and within 2 for PACMANN and PILLAR. This changes with corpus size, because the index grows linearly with $N$ while the per-search cost of a private first stage need not. Tiptoe's is 40.79\,MiB on NQ and 40.98\,MiB on MS~MARCO, and its paper reports 56.9\,MiB per query in all at 364M documents; PACMANN's grows by 18\% from NQ to MS~MARCO. \ours{} shares this only if the cluster size, not $L$, is fixed. With $L$ fixed, every cluster record grows with $N$ and the break-even stays below 9 searches. With $N/L=540$, the record and bucket shapes do not change, so at $p=256$ Stage~1 costs 348\,MiB per search at every size and the break-even grows with $N$. We measured the loss against exhaustive search on subsamples of our two largest corpora (three runs each, every relevant document kept). On MS~MARCO, from 1.1M to 8.8M documents, it does not grow: 1.7--2.4 points at $p=256$ and 0.7--1.4 at $p=512$, and the break-even reaches 5.9 searches at 8.8M. On MIRACL, from 1.1M to 32.9M passages, the loss at $p=256$ rises from 1.7 to 4.6 points up to 8.8M and then levels off at 5.4, while the fraction read falls thirtyfold, and the break-even reaches 22.0 searches at 32.9M.

\emph{Corpus updates.}
PBC stores each record in three buckets, so changing one document in place re-preprocesses six buckets, three cluster and three text buckets, which took 1{,}155.62\,s; a bucket's cost does not depend on how many of its records changed, so updates are best batched into periodic re-preprocessing.

Supplementary Section~\ref{sec:supp_placement} states what each figure in this section is and is not, including which totals are arithmetic over measured parts, what the batch-placement audit does and does not bound, and that no end-to-end search latency is measured for any system.

\section{Discussion}
\emph{Against a Malicious Server.}
Theorem~\ref{thm:security} is proved for a semi-honest server.
The client's only messages are batch PIR queries, and their number, sizes and order do not depend on the answers it receives: after a malformed answer the client still selects $R$ indices and sends a Stage~2 batch of the same shape. The indices it requests in Stage~2 do depend on the Stage~1 answer, but only through a batch PIR query, which hides them.
Query privacy therefore extends to a server that deviates in what it stores or answers, provided that the lattice parameters and the public randomness of the PIR are fixed by the client or derived from a public seed rather than chosen by the server; we state this as a condition, not a theorem.
To achieve correctness against a malicious server, the client would have to check every step the server performs.
A verifiable PIR scheme~\cite{rathee2026verifiable} covers the answers of both stages: it allows the client to check that an answer matches the PIR database.
The client would also have to verify the setup phase, where the server embeds, quantizes, and clusters the corpus.
Verifying it would require a general-purpose proof system such as a SNARK.

\emph{Combination with Graph-Based ANNS.}
The first stage of \ours{} uses IVF and SAQ, and the choice of IVF is what makes its PIR queries non-adaptive: the client picks $p$ clusters from the centroids it already holds, and issues all $p$ queries at once.
Quantization is orthogonal to this choice, and graph-based ANNS is combined with quantization in the non-private setting~\cite{jayaram2019diskann}, where the traversal computes its similarities from compressed vectors rather than the original ones.
A graph-based method, however, moves from vertex to vertex, at each step computing similarities only for the neighbors of the current vertex.
In private retrieval, the client therefore learns which vertices to visit next only after the current step returns.
Each step therefore has to be a separate PIR query, as in PACMANN (Section~\ref{sec:previous}), and under a server-preprocessing PIR the server's computation is the number of steps times the cost of one query over $\mathsf{DB}_{\mathsf{PIR}}$.
We leave to future work a graph-based method for private retrieval that either converges in few steps or makes the server's computation independent of the number of steps.

\section{Conclusion}
We presented \ours{}, a private retrieval protocol that chooses its retrieval structure and its scorer together: a bi-encoder selects candidates by using vector similarity in the first stage, and a cross-encoder ranks them in the second.
Every previous private retrieval system scores with vector similarity alone, and \ours{} shows that a stronger scorer is available to a client that computes the scores itself.
To improve efficiency in the first stage, \ours{} stores the bi-encoder vectors quantized with SAQ, a state-of-the-art quantization-based ANNS method, which reduces the size of the database that PIR runs over.
Across six full corpora, a nominal 2-bit representation preserves at least 99.1\% of the matched FP32 pipeline's nDCG on our 400-query subsets, and 99.5\% over the full evaluation splits, while reducing its padded cluster database by 12.6--13.0 times.
On seven text corpora and two cross-modal workloads, \ours{} has the highest nDCG@10 on eight of the nine workloads, at 197 to 527\,MiB of communication per search on the text corpora.
With the same cross-encoder reranking their own candidates, Tiptoe and PACMANN stay 8.34 to 50.64 and 3.68 to 26.83 points behind on every workload, and PILLAR stays 0.52 to 10.77 points behind on seven of its eight workloads and leads on DBpedia by 1.71, at about 20 times the communication. Costed on the same PIR as \ours{}, PACMANN and PILLAR need 2.8 to 5.2 and 13.8 to 31.7 times its communication per search.
\ours{} also scores higher than a private ColBERTv2 protocol on four of the six corpora, and on NQ, reading that protocol's token index alone costs 1.8 to 2.9 times what our whole first stage spends.
LateOn ranks at or above \ours{} on five of the six corpora and holds six to eleven times the data to do it, and private retrieval has to read that data through PIR.
These results support choosing precision for the final scorer rather than maximizing ANN recall alone.

\bibliographystyle{ACM-Reference-Format}
\bibliography{arXiv/bib}

\clearpage
\appendix
\setcounter{table}{0}
\setcounter{figure}{0}
\renewcommand{\thetable}{S\arabic{table}}
\renewcommand{\thefigure}{S\arabic{figure}}
\renewcommand{\theHtable}{supp.\arabic{table}}
\renewcommand{\theHfigure}{supp.\arabic{figure}}
\setcounter{topnumber}{3}
\setcounter{totalnumber}{5}
\twocolumn[{\begin{center}
\LARGE Supplementary Material\\[4pt]
\large \ours{}: Private Retrieval Beyond Vector Similarity
\end{center}\vskip 8pt}]
\section{Security Proof}
We now prove the query privacy of \ours{}. In \ours{}, the client runs the protocol at most $Q$ times.

\begin{theorem}
\label{thm:security}
Let $\Pi_1$ and $\Pi_2$ be the batch PIR schemes in Fig.~\ref{fig:protocol} for $\overline{\mathsf{DB}}$ with batch size $p$ and for $\mathsf{DB}$ with batch size $R$. If $\Pi_1$ is $Q_1$-query secure, $\Pi_2$ is $Q_2$-query secure, and $Q \leq \min(Q_1, Q_2)$, then \ours{} is query private under Definition~\ref{def:query-privacy}.
\end{theorem}
\begin{proof}
We construct $\mathsf{Sim}$ and use hybrids to show that $\mathsf{View}_{\mathsf{Real}}$ and $\mathsf{View}_{\mathsf{Ideal}}$ are indistinguishable.

In \ours{}, $\mathsf{Setup}$ embeds $\mathsf{DB}$, clusters the resulting vectors into $L$ clusters, quantizes each vector against the centroid of its cluster, and concatenates the codes of each cluster into one record of $\overline{\mathsf{DB}}$. It then runs $\mathsf{BatchPIR.Setup}$ twice, on $\overline{\mathsf{DB}}$ with batch size $p$ and on $\mathsf{DB}$ with batch size $R$.
Its output is the public parameter $\mathsf{pp} = (\mathsf{pp}_1, \mathsf{pp}_2, \mathsf{params})$, which both parties get, and the encoded database $\widehat{\mathsf{DB}} = (\widehat{\mathsf{DB}}_1, \widehat{\mathsf{DB}}_2)$, which $\mathcal{S}$ gets.
The sizes $L$, $N$ and batch sizes $p$, $R$ are in $\mathsf{pp}$.

In each execution, $\mathcal{C}$ sends exactly two messages: the query $\mathsf{q}_1$ of Stage 1, an output of $\mathsf{BatchPIR.Query}(\mathsf{pp}_1, I_{\mathsf{Real},1})$, and the query $\mathsf{q}_2$ of Stage 2, an output of $\mathsf{BatchPIR.Query}(\mathsf{pp}_2, I_{\mathsf{Real},2})$.
By the convention of Definition~\ref{def:pir}, this holds also when the batching construction fails, since the failure is handled inside $\mathsf{BatchPIR.Query}$.

$\mathsf{Sim}(1^\lambda, \mathsf{pp})$ fixes index sequences $I_{\mathsf{Ideal},1} \in [L]^p$ and $I_{\mathsf{Ideal},2} \in [N]^R$.
In each execution, $\mathsf{Sim}$ acts as $\mathcal{C}$ does, except that it calls $\mathsf{BatchPIR.Query}$ on $I_{\mathsf{Ideal},1}$ and $I_{\mathsf{Ideal},2}$ instead of $I_{\mathsf{Real},1}$ and $I_{\mathsf{Real},2}$, and discards the answers it receives.
It matches $\mathcal{C}$'s message count and order.

We define three hybrid views. Let $\mathsf{H}_0 := \mathsf{View}_{\mathsf{Real}}$, in which $\mathcal{C}$ generates the messages of both stages.
Let $\mathsf{H}_1$ be the view in which $\mathcal{C}$ generates the message of Stage 1 and $\mathsf{Sim}$ generates the message of Stage 2.
Let $\mathsf{H}_2 := \mathsf{View}_{\mathsf{Ideal}}$, in which $\mathsf{Sim}$ generates the messages of both stages.

\emph{$\mathsf{H}_0$ and $\mathsf{H}_1$.}
Let $\adv$ be a probabilistic polynomial-time adversary acting as the server which distinguishes $\mathsf{H}_0$ from $\mathsf{H}_1$.
We build $\mathcal{B}_1$ against the query security of $\Pi_2$ using $\adv$.
On input $\mathsf{DB}$, $\mathcal{B}_1$ submits $\mathsf{DB}$ to its challenger and receives $(\mathsf{pp}_2, \widehat{\mathsf{DB}}_2)$. It performs the remaining steps of $\mathsf{Setup}$ itself:
it embeds $\mathsf{DB}$, clusters, quantizes, builds $\overline{\mathsf{DB}}$ and $\mathsf{params}$, and runs $(\mathsf{pp}_1, \widehat{\mathsf{DB}}_1) \gets \mathsf{BatchPIR.Setup}(1^\lambda, \overline{\mathsf{DB}}, p)$. It gives $(1^\lambda, \mathsf{DB}, \mathsf{pp}, \widehat{\mathsf{DB}})$ to $\adv$.
In each of the $Q$ executions, $\mathcal{B}_1$ receives the query chosen by $\adv$, runs Stage 1 exactly as $\mathcal{C}$ does, and recovers from $\mathsf{BatchPIR.Recon}$ the index sequence $I_{\mathsf{Real},2}$ that $\mathcal{C}$ would use in Stage 2.
Instead of running $\mathsf{BatchPIR.Query}$ itself, $\mathcal{B}_1$ submits $(I_{\mathsf{Real},2}, I_{\mathsf{Ideal},2})$ to $\mathcal{Q}_b$ and forwards the returned query to $\adv$ as the message of Stage 2.
$\mathcal{B}_1$ outputs whatever $\adv$ outputs.

The setup values and the Stage 1 messages are distributed exactly as in the protocol, so $\adv$ sees $\mathsf{H}_0$ when $b = 0$ and $\mathsf{H}_1$ when $b = 1$.
Over the $Q$ executions $\mathcal{B}_1$ makes at most $Q \leq Q_2$ queries to $\mathcal{Q}_b$, hence
\[
\bigl| \Pr[\adv(\mathsf{H}_0) = 1] -  \Pr[\adv(\mathsf{H}_1) = 1] \bigr| \leq \mathsf{negl}(\lambda).
\]

\emph{$\mathsf{H}_1$ and $\mathsf{H}_2$.}
Let $\adv$ distinguish $\mathsf{H}_1$ from $\mathsf{H}_2$.
In both hybrids, the message of Stage 2 is an output of $\mathsf{BatchPIR.Query}(\mathsf{pp}_2, I_{\mathsf{Ideal},2})$.
We build $\mathcal{B}_2$ against the query security of $\Pi_1$ using $\adv$.
On input $\mathsf{DB}$, $\mathcal{B}_2$ embeds, clusters and quantizes as $\mathsf{Setup}$ does, builds $\overline{\mathsf{DB}}$ and $\mathsf{params}$, and submits $\overline{\mathsf{DB}}$ to its challenger, receiving $(\mathsf{pp}_1, \widehat{\mathsf{DB}}_1)$.
It runs $(\mathsf{pp}_2, \widehat{\mathsf{DB}}_2) \gets \mathsf{BatchPIR.Setup}(1^\lambda, \mathsf{DB}, R)$ itself and gives $(1^\lambda, \mathsf{DB}, \mathsf{pp}, \widehat{\mathsf{DB}})$ to
$\adv$.
In each of the $Q$ executions, $\mathcal{B}_2$ receives the query chosen by $\adv$, computes the index sequence $I_{\mathsf{Real},1} \in [L]^p$ as $\mathcal{C}$ does, submits $(I_{\mathsf{Real},1}, I_{\mathsf{Ideal},1})$ to $\mathcal{Q}_b$, and forwards the returned query to $\adv$ as the message of Stage 1.
It then discards $\mathsf{a}_1$ and, as $\mathsf{Sim}$ does in both hybrids, runs $(\mathsf{q}_2, \cdot) \gets \mathsf{BatchPIR.Query}(\mathsf{pp}_2, I_{\mathsf{Ideal},2})$ and sends $\mathsf{q}_2$ as the message of Stage 2.
It outputs whatever $\adv$ outputs.
$\adv$ sees $\mathsf{H}_1$ when $b = 0$ and $\mathsf{H}_2$ when $b = 1$, and $\mathcal{B}_2$ makes at most $Q \leq Q_1$ queries to $\mathcal{Q}_b$, hence
\[
\bigl| \Pr[\adv(\mathsf{H}_1) = 1] -  \Pr[\adv(\mathsf{H}_2) = 1] \bigr| \leq \mathsf{negl}(\lambda).
\]

Combining the two bounds, for every probabilistic polynomial-time $\adv$,
\[
\bigl| \Pr[\adv(\mathsf{View}_{\mathsf{Real}}) = 1] - 
\Pr[\adv(\mathsf{View}_{\mathsf{Ideal}}) = 1] \bigr| \leq \mathsf{negl}(\lambda).
\]
\end{proof}
\section{Private Retrieval with ColBERTv2}
\begingroup
\setlength{\parindent}{0pt}
\let\originalfbox\fbox
\renewcommand{\fbox}[1]{\originalfbox{\ignorespaces#1\unskip}}
We describe the full private retrieval protocol that scores with ColBERTv2~\cite{santhanam2022colbertv2} in Fig.~\ref{fig:protocol_late}.
Every record of $\overline{\mathsf{DB}}_1$ holds $M$ codes and every record of $\overline{\mathsf{DB}}_2$ holds $T_d$ codes, so that the size of a batch PIR answer does not depend on which record the client fetches.
The implementation measured in Section~\ref{sec:comparison_late_interaction} stores each cluster's codes as 64\,KiB pages instead and fetches a public, query-independent page budget per search, the sum of the largest per-cluster page counts over the $pT_q$ probed clusters (446 pages at one bit and 722 at two on NQ), so its Stage~1 batch is larger than $pT_q$; the figure keeps the one-record-per-cluster abstraction.
The protocol is query private under Definition~\ref{def:query-privacy} by the same argument as \ours{}, since the client sends only batch PIR queries and their batch sizes are fixed by $p$, $T_q$, $R$, and $K$.
In this protocol, a code in $\overline{\mathsf{DB}}_1$ includes both the cluster index and the document index; since $\overline{\mathsf{DB}}_2$ is arranged by document, its codes need not include the document index.

\begin{figure*}[t]
\fbox{
\parbox{\dimexpr\linewidth-2\fboxsep-2\fboxrule-2pt\relax}{
\textbf{Parameters}: $\mathcal{C}$ and $\mathcal{S}$ denote the client and the server.
$\mathcal{C}$ runs the protocol for at most $Q$ queries.
$\mathsf{EncQ}: \mathcal{D} \to \mathbb{R}^{T_q \times d}$ and $\mathsf{EncD}: \mathcal{D}^N \to \mathbb{R}^{NT_d \times d}$ denote the ColBERTv2 query and document encoders, which output one $d$-dimensional vector per token, where a query is padded to $T_q$ tokens and a document to $T_d$ tokens; $\mathsf{Quant}$ denotes the ColBERTv2 quantizer. 
$\lambda$ denotes the security parameter, $L$ the number of clusters, $M$ the number of token vectors in the largest cluster, $p$ the number of clusters the client retrieves per query token, $R$ the number of candidates, $K$ the number of returned documents, and $m$ the code length of a quantized token vector.

\vspace{5pt}
\textbf{Setup}:
\begin{itemize}
    \item $\mathcal{S}$ encodes its database as $\mathsf{DB}' \gets \mathsf{EncD}(\mathsf{DB})$, clusters $\mathsf{DB}'$ into $L$ clusters, and computes the centroids $\{\mathbf{c}_i\}_{i \in [L]}$.
    \item $\mathcal{S}$ quantizes each vector against the centroid of its cluster as $(\mathsf{params}, \mathsf{DB}'') \gets \mathsf{Quant}(\mathsf{DB}', \{\mathbf{c}_i\}_{i \in [L]})$, where every code has $m$ bits.
    For each cluster, $\mathcal{S}$ concatenates its codes and pads to $Mm$ bits, giving $\overline{\mathsf{DB}}_1 \in \{0,1\}^{L \times Mm}$.
    \item $\mathcal{S}$ rearranges $\mathsf{DB}'' \in \{0,1\}^{NT_d \times m}$ by document,  giving $\overline{\mathsf{DB}}_2 \in \{0,1\}^{N \times T_d m}$.
    \item $\mathcal{S}$ runs $(\mathsf{pp}_1, \widehat{\mathsf{DB}}_1) \gets \mathsf{BatchPIR.Setup}(1^\lambda, \overline{\mathsf{DB}}_1, pT_q)$, $(\mathsf{pp}_2, \widehat{\mathsf{DB}}_2) \gets \mathsf{BatchPIR.Setup}(1^\lambda, \overline{\mathsf{DB}}_2, R)$, and $(\mathsf{pp}_3, \widehat{\mathsf{DB}}_3) \gets \mathsf{BatchPIR.Setup}(1^\lambda, \mathsf{DB}, K)$.
    \item $\mathcal{S}$ sends $\mathsf{pp}_1$, $\mathsf{pp}_2$, $\mathsf{pp}_3$, and $\mathsf{params}$ to $\mathcal{C}$.
\end{itemize}

\textbf{Stage 1 (Candidate Selection)}:
\begin{itemize}
    \item $\mathcal{C}$ encodes its query by $\mathsf{EncQ}$, and for each of the $T_q$ resulting vectors, selects the indices of the $p$ centroids with the largest cosine similarity to it. Let $I_1 \in [L]^{pT_q}$ be the resulting index sequence.
    \item $\mathcal{C}$ runs $(\mathsf{q}_{1}, \mathsf{s}_{1}) \gets \mathsf{BatchPIR.Query}(\mathsf{pp}_1, I_1)$ and sends $\mathsf{q}_{1}$ to $\mathcal{S}$.
    \item $\mathcal{S}$ runs $\mathsf{a}_{1} \gets \mathsf{BatchPIR.Answer}(\mathsf{pp}_1, \widehat{\mathsf{DB}}_1, \mathsf{q}_{1})$ and returns $\mathsf{a}_{1}$ to $\mathcal{C}$.
    \item $\mathcal{C}$ runs $\mathsf{BatchPIR.Recon}(\mathsf{pp}_1, \mathsf{s}_{1}, \mathsf{a}_{1})$ and parses it to obtain the document indices and the codes of the vectors in the $pT_q$ fetched clusters.
    From these document indices and codes, $\mathcal{C}$ scores each document appearing in them against its query as ColBERTv2 does, and selects the index sequence $I_2 \in [N]^R$ of the $R$ highest-scoring documents.
\end{itemize}

\textbf{Stage 2 (Reranking)}:
\begin{itemize}
    \item $\mathcal{C}$ runs $(\mathsf{q}_{2}, \mathsf{s}_{2}) \gets \mathsf{BatchPIR.Query}(\mathsf{pp}_2, I_2)$ and sends $\mathsf{q}_{2}$ to $\mathcal{S}$.
    \item $\mathcal{S}$ runs $\mathsf{a}_{2} \gets \mathsf{BatchPIR.Answer}(\mathsf{pp}_2, \widehat{\mathsf{DB}}_2, \mathsf{q}_{2})$ and returns $\mathsf{a}_{2}$ to $\mathcal{C}$.
    \item $\mathcal{C}$ runs $\mathsf{BatchPIR.Recon}(\mathsf{pp}_2, \mathsf{s}_{2}, \mathsf{a}_{2})$ and parses it to obtain the codes of all tokens of $\mathsf{DB}[I_2]$.
    From all of these codes, $\mathcal{C}$ scores the $R$ documents against its query as ColBERTv2 does, and selects the index sequence $I_3 \in [N]^K$ of the $K$ highest-scoring documents.
\end{itemize}

\textbf{Stage 3 (Document Retrieval)}:
\begin{itemize}
    \item $\mathcal{C}$ runs $(\mathsf{q}_{3}, \mathsf{s}_{3}) \gets \mathsf{BatchPIR.Query}(\mathsf{pp}_3, I_3)$ and sends $\mathsf{q}_{3}$ to $\mathcal{S}$.
    \item $\mathcal{S}$ runs $\mathsf{a}_{3} \gets \mathsf{BatchPIR.Answer}(\mathsf{pp}_3, \widehat{\mathsf{DB}}_3, \mathsf{q}_{3})$ and returns $\mathsf{a}_{3}$ to $\mathcal{C}$.
    \item $\mathcal{C}$ runs $(\mathsf{doc}_1, \dots, \mathsf{doc}_K) \gets \mathsf{BatchPIR.Recon}(\mathsf{pp}_3, \mathsf{s}_{3}, \mathsf{a}_{3})$ and outputs these $K$ documents.
\end{itemize}
}}
\Description{Pseudocode of a private retrieval protocol that scores with ColBERTv2.}
\caption{A private retrieval protocol with ColBERTv2}
\label{fig:protocol_late}
\end{figure*}
\endgroup
\section{Evaluation Detail}
This supplement retains the full operating-point data and separates the current low-budget setting from earlier controls. Main-text communication accounting is on NQ; physical storage is reported on all six corpora. The NQ PIR parameters do not determine message lengths on another corpus without constructing its padded bucket shapes. Capacity padding below means what it means in the main text: every cluster record is padded to $c=\lceil1.5N/L\rceil$ slots so that all records are the same length, which makes a reported database size half again the documents it holds.

\subsection{Cluster Probe, Precision and Candidate Sweeps}
Tables~\ref{tab:supp_sweeps_all} and~\ref{tab:supp_r_full} give the FP32 cluster probe sweep at $R=32$ and the SAQ2 candidate sweep at $p=64,128$, respectively; they vary different controls. Selection on these queries is descriptive; the probe cap $p\le128$ is imposed before the 0.5-point rule, not obtained from that rule. The precision sweep in Table~\ref{tab:supp_bits_full} also reports the absolute MRR, nDCG and ANN recall@10 behind the figure.

\begin{table*}[!tbp]
\centering\footnotesize
\setlength{\tabcolsep}{3pt}
\caption{FP32 cluster probe sweep at $R=32$, 400 queries per corpus. Cells report MRR/nDCG/ANN recall at 10 ($\times100$). These descriptive values expose the $p\le128$ probe cap and the joint 0.5-point selection rule.}
\label{tab:supp_sweeps_all}
\begin{tabular}{lrrrrrr}
\toprule
$p$ & NQ & HotpotQA & MS~MARCO & FEVER & Climate-FEVER & DBpedia \\
\midrule
1 & 26.85/27.43/36.78 & 36.49/25.57/25.53 & 18.33/20.89/43.02 & 36.64/35.26/25.78 & 33.28/22.51/43.25 & 48.31/22.48/28.25 \\
4 & 41.32/42.90/59.93 & 58.52/44.21/47.26 & 26.83/31.04/65.42 & 62.06/60.29/47.15 & 45.50/32.92/69.24 & 62.76/32.23/48.16 \\
16 & 50.38/52.95/76.84 & 76.11/60.93/68.54 & 32.17/37.66/80.79 & 79.21/77.43/65.65 & 51.03/38.11/84.05 & 70.99/38.51/65.65 \\
32 & 52.81/55.86/82.61 & 82.79/67.50/77.17 & 34.08/39.81/86.29 & 84.55/82.90/73.59 & 52.29/39.50/89.26 & 72.89/40.31/72.61 \\
64 & 55.83/59.31/87.80 & 88.22/72.87/84.78 & 35.44/41.47/90.33 & 88.37/86.85/80.37 & 53.33/40.53/92.87 & 74.48/41.73/78.93 \\
100 & 57.02/60.62/90.72 & 90.75/75.56/88.76 & 35.88/42.00/92.33 & 90.41/88.99/83.94 & 53.33/40.57/94.58 & 75.14/42.22/82.63 \\
128 & 57.64/61.28/92.38 & 91.48/76.56/90.73 & 36.04/42.21/93.47 & 90.80/89.41/85.92 & 53.54/40.76/95.38 & 75.89/42.79/84.49 \\
256 & 58.67/62.61/95.74 & 92.83/78.64/94.87 & 36.59/42.98/96.07 & 92.67/91.36/91.03 & 53.80/40.92/97.16 & 76.82/44.21/89.31 \\
512 & 59.17/63.28/97.77 & 93.30/79.45/97.39 & 37.34/43.89/97.88 & 93.71/92.38/95.20 & 53.98/41.10/98.32 & 77.46/45.22/93.62 \\
\bottomrule
\end{tabular}

\end{table*}

\begin{table*}[!tbp]
\centering\footnotesize
\setlength{\tabcolsep}{3pt}
\caption{Complete precision sweep at the selected $p$, $R=32$. Each cell reports MRR/nDCG/ANN recall at 10 ($\times100$), on the same 400 queries. The first column is nominal SAQ bits per dimension. Matched FP32 final quality is in Table~\ref{tab:eval_quality}.}
\label{tab:supp_bits_full}
\begin{tabular}{lrrrrrr}
\toprule
Bits & NQ & HotpotQA & MS~MARCO & FEVER & Climate-FEVER & DBpedia \\
\midrule
0.5 & 55.63/58.48/54.17 & 82.81/66.00/40.02 & 34.39/39.94/55.43 & 88.38/86.56/49.46 & 51.37/37.94/47.06 & 74.15/41.20/47.59 \\
1 & 57.15/60.54/73.40 & 91.33/75.73/65.38 & 34.35/40.11/68.24 & 90.90/89.33/68.32 & 53.46/40.26/68.88 & 75.66/42.80/66.04 \\
1.5 & 57.62/61.25/80.14 & 91.46/76.50/73.65 & 35.40/41.44/79.68 & 90.83/89.28/74.23 & 53.59/40.49/75.76 & 75.06/42.66/72.42 \\
2 & 57.60/61.24/83.93 & 91.40/76.31/78.42 & 35.44/41.49/83.41 & 90.92/89.33/78.59 & 52.95/40.20/81.57 & 75.27/42.81/75.44 \\
3 & 57.73/61.29/88.14 & 91.30/76.31/85.43 & 35.24/41.21/86.69 & 90.84/89.37/82.33 & 53.19/40.35/86.94 & 75.36/42.72/80.48 \\
4 & 57.49/61.09/89.97 & 91.50/76.39/87.78 & 35.54/41.54/88.34 & 90.80/89.41/83.96 & 53.11/40.42/90.05 & 75.59/42.77/82.50 \\
\bottomrule
\end{tabular}
\end{table*}

\begin{table}[!htbp]
\centering\footnotesize
\setlength{\tabcolsep}{2.5pt}
\caption{SAQ2 across cluster probe and candidate budgets, 400 queries per corpus; each entry is MRR@10/nDCG@10 ($\times100$).}
\label{tab:supp_r_full}
\begin{tabular}{lrcccc}
\toprule
Corpus & $p$ & $R=32$ & $R=64$ & $R=128$ & $R=256$ \\
\midrule
NQ & 64 & 55.72/59.17 & 55.98/59.40 & 55.57/59.03 & 55.35/58.72 \\
 & 128 & 57.60/61.24 & 57.82/61.40 & 57.27/60.91 & 57.05/60.59 \\
HotpotQA & 64 & 88.12/72.76 & 88.21/73.69 & 88.33/74.50 & 88.58/75.04 \\
 & 128 & 91.40/76.31 & 91.56/77.52 & 91.57/78.32 & 91.87/78.96 \\
MS~MARCO & 64 & 35.44/41.49 & 34.98/40.70 & 35.00/40.62 & 34.92/40.49 \\
 & 128 & 36.17/42.41 & 35.74/41.63 & 35.62/41.39 & 35.58/41.36 \\
FEVER & 64 & 88.49/86.79 & 88.05/86.61 & 87.64/86.19 & 87.42/86.03 \\
 & 128 & 90.92/89.33 & 90.55/89.19 & 90.04/88.62 & 89.77/88.40 \\
Climate-FEVER & 64 & 52.95/40.20 & 53.00/39.99 & 52.24/39.23 & 50.83/37.90 \\
 & 128 & 53.10/40.48 & 52.95/40.24 & 52.25/39.42 & 50.82/38.04 \\
DBpedia & 64 & 73.72/41.43 & 73.85/40.92 & 73.09/40.41 & 72.47/40.01 \\
 & 128 & 75.27/42.81 & 75.27/42.28 & 74.41/41.78 & 73.63/41.33 \\
\bottomrule
\end{tabular}
\end{table}

\begin{table}[!htbp]
\centering\footnotesize
\setlength{\tabcolsep}{3pt}
\caption{Candidate-budget control: SAQ2 at fixed $p=128$, 400 queries. Scores are nDCG@10; $\Delta$ is $R=32$ minus $R=256$ (points). The main setting instead uses $p=64$ on MS~MARCO and Climate-FEVER.}
\label{tab:eval_followup_quality}
\begin{tabular}{@{}lrrr@{}}
\toprule
Corpus & $R=256$ & $R=32$ & $\Delta$ \\
\midrule
NQ & 60.59 & 61.24 & +0.65 \\
HotpotQA & 78.96 & 76.31 & -2.65 \\
MS~MARCO & 41.36 & 42.41 & +1.05 \\
FEVER & 88.40 & 89.33 & +0.93 \\
Climate-FEVER & 38.04 & 40.48 & +2.44 \\
DBpedia & 41.33 & 42.81 & +1.48 \\
\bottomrule
\end{tabular}
\end{table}

\begin{table}[!htbp]
\centering\footnotesize
\setlength{\tabcolsep}{2.5pt}
\caption{Scorer-size trade-off on the same SAQ2/$R=32$ candidates. Each cell is nDCG@10 / CPU seconds / GPU milliseconds. Quality uses 400 queries; times are five-query means after warmup, including tokenization, on four CPU cores or one L40S. This harness differs from the client replay.}
\label{tab:eval_ce_ladder}
\begin{tabular}{@{}lrrr@{}}
\toprule
Corpus & 17M & 150M & 400M \\
\midrule
NQ & 61.65/0.41/20 & 66.21/7.68/136 & 67.98/21.81/350 \\
HotpotQA & 76.25/0.23/14 & 77.20/4.20/81 & 77.90/12.04/204 \\
MS~MARCO & 41.96/0.14/11 & 45.15/2.81/62 & 44.80/7.77/151 \\
FEVER & 88.96/0.60/24 & 89.81/10.47/168 & 89.83/27.09/432 \\
Climate-FEVER & 40.33/0.57/24 & 43.85/10.39/171 & 43.50/27.34/437 \\
DBpedia & 42.13/0.28/14 & 44.90/5.30/93 & 45.63/13.90/230 \\
\bottomrule
\end{tabular}
\end{table}

\subsection{Matched Precision and Estimator Ablation}
Tables~\ref{tab:supp_mrr_ablation} and~\ref{tab:supp_precision_intervals} supplement the main nDCG table. The SAQ2-versus-FP32 minimum retention, computed from the three-seed means, is 99.19\%.

\begin{table}[!htbp]
\centering\footnotesize
\setlength{\tabcolsep}{3pt}
\caption{MRR@10 for matched pipelines, and the nDCG effect of adding the default cross-encoder to SAQ2 estimator-only ranking at selected $p$, $R=32$. $\Delta_{CE}$ is CE minus estimator-only.}
\label{tab:supp_mrr_ablation}
\begin{tabular}{lrrrr}
\toprule
Corpus & FP32 & SAQ1 & SAQ2 & $\Delta_{CE}$ \\
\midrule
NQ & 57.64 & 57.15 & 57.60 & +7.27 \\
HotpotQA & 91.48 & 91.33 & 91.40 & +6.26 \\
MS~MARCO & 35.44 & 34.35 & 35.44 & -0.09 \\
FEVER & 90.80 & 90.90 & 90.92 & +1.78 \\
Climate-FEVER & 53.33 & 53.46 & 52.95 & +3.55 \\
DBpedia & 75.89 & 75.66 & 75.27 & +2.16 \\
\bottomrule
\end{tabular}
\end{table}

\begin{table}[!htbp]
\centering\footnotesize
\setlength{\tabcolsep}{1.5pt}
\caption{Additional nDCG contrasts (differences in points) at selected $p$, $R=32$. SAQ1/SAQ2/SAQ4 denote nominal SAQ bits.}
\label{tab:supp_precision_intervals}
\resizebox{\columnwidth}{!}{%
\begin{tabular}{@{}lrrr@{}}
\toprule
Corpus & SAQ1$-$FP32 & SAQ2$-$SAQ1 & SAQ4$-$SAQ1 \\
\midrule
NQ & $-0.74$ & $0.70$ & $0.55$ \\
HotpotQA & $-0.83$ & $0.58$ & $0.66$ \\
MS~MARCO & $-1.36$ & $1.38$ & $1.43$ \\
FEVER & $-0.08$ & $0.00$ & $0.08$ \\
Climate-FEVER & $-0.27$ & $-0.06$ & $0.16$ \\
DBpedia & $0.01$ & $0.01$ & $-0.03$ \\
\bottomrule
\end{tabular}}
\end{table}

\subsection{Full Evaluation Splits and Development/Test Control}
Full-split query counts, MRR, exhaustive FP32 and estimator-only scores, and results excluding the 400-query subsets used for selection are preserved in the accompanying summary.

Because we selected the retrieval structure on the 400-query subsets, we re-measure nDCG@10 on all evaluation queries with the same retrieval structure and cross-encoder (Table~\ref{tab:eval_fullsplit}). SAQ2 loses at most 0.35 points of nDCG@10 against FP32 on the six corpora. The cross-encoder now increases nDCG@10 over the Stage~1 ranking alone on all six corpora; on MS~MARCO, its change of $-0.09$ points on the subset becomes $+1.63$. All evaluation queries include the 400 queries used for selection, and removing them changes SAQ2 nDCG@10 by at most 0.80 points (last column of Table~\ref{tab:eval_fullsplit}).

\begin{table}[!htbp]
\centering\footnotesize
\setlength{\tabcolsep}{3pt}
\caption{nDCG@10 ($\times100$) on all 26{,}438 evaluation queries, with the settings of Table~\ref{tab:eval_quality}; $\Delta_{CE}$ is SAQ2 CE minus estimator-only. The last column drops the 400 queries that fixed $p$ and $R$, which leaves no DBpedia query. MS~MARCO uses development judgments.}
\label{tab:eval_fullsplit}
\begin{tabular}{@{}lrrrrr@{}}
\toprule
Corpus & Queries & FP32 CE & SAQ2 CE & $\Delta_{CE}$ & SAQ2 CE$^{\dagger}$ \\
\midrule
NQ & 3{,}452 & 60.84 & 60.74 & +4.33 & 60.68 \\
HotpotQA & 7{,}405 & 75.42 & 75.07 & +6.17 & 75.00 \\
MS~MARCO & 6{,}980 & 42.23 & 42.17 & +1.63 & 42.21 \\
FEVER & 6{,}666 & 88.71 & 88.74 & +2.16 & 88.70 \\
Climate-FEVER & 1{,}535 & 42.42 & 42.46 & +5.16 & 43.26 \\
DBpedia & 400 & 42.79 & 42.81 & +2.16 & -- \\
\bottomrule
\end{tabular}
\end{table}

A separate selection study uses 400 further queries on NQ, HotpotQA and Climate-FEVER, disjoint from the main 400-query subsets and split into 200 development and 200 test queries. On FP32 development results, the rule selects $(p,R)$ within 0.5 points of both best metrics, preferring smaller $p$ and then $R$; if infeasible, it minimizes the larger metric regret. It then selects the smallest SAQ bit budget meeting the matched-FP32 criterion or retains FP32. This study does not apply the main $p\le128$ cap. The decisions are frozen before test scoring, but these queries had appeared in earlier baseline experiments and are not a project-wide untouched test set.

\begin{table}[!htbp]
\centering\footnotesize
\setlength{\tabcolsep}{3pt}
\caption{Separate development-selected configurations on 200 test queries per corpus. $b=32$ is FP32. This uncapped rule differs from the main operating-point choice.}
\label{tab:eval_development}
\begin{tabular}{lrrrrrr}
\toprule
Corpus & $p$ & $R$ & $b$ & MRR & nDCG & Crecall@$R$ \\
\midrule
NQ & 512 & 32 & 2 & 54.03 & 59.96 & 90.75 \\
HotpotQA & 512 & 128 & 2 & 92.27 & 78.97 & 84.75 \\
Climate-FEVER & 256 & 64 & 32 & 56.19 & 42.91 & 62.98 \\
\bottomrule
\end{tabular}
\end{table}

On NQ the selected setting has 7.00 points lower candidate recall and 1.85 points higher nDCG than FP32 at $p=512,R=256$. HotpotQA's selected SAQ2 setting loses 0.93 points nDCG to its matched FP32 setting. Climate-FEVER retains FP32 because neither compressed budget meets the development criterion. Precision is corpus-dependent; two bits do not always suffice.

\subsection{Models and Token Representations}
DenseOn's training sources and the Ettin reranker data mixture include evaluation-domain training data~\cite{sourty2026denseon,ettinTrainingData}. The released ColBERTv2 checkpoint is trained on MS~MARCO~\cite{santhanam2022colbertv2}. Within-pipeline precision contrasts keep the model fixed; cross-pipeline results also reflect different models and training.

The main-text scorer ladder uses identical selected SAQ2/$R=32$ candidates and text across its three cross-encoder sizes. Table~\ref{tab:eval_native_storage} retains per-corpus native token storage.

\begin{table}[!htbp]
\centering
\footnotesize
\setlength{\tabcolsep}{3pt}
\caption{Stored representation volumes, in GiB. Native ColBERTv2 counts unpadded centroid IDs and packed residuals; \ours{} counts SAQ2 entries with capacity padding. Native posting lists, document offsets, and codec parameters are excluded. Neither column includes text, PBC replication, or cryptographic expansion. This is not a complete-index or PIR-latency comparison.}
\label{tab:eval_native_storage}
\begin{tabular}{lrrrr}
\toprule
& Stored tokens & \multicolumn{2}{c}{Native payload} & \ours{} \\
Corpus & per document & 1-bit & 2-bit & SAQ2 \\
\midrule
NQ & 92.5 & 4.62 & 8.32 & 0.91 \\
HotpotQA & 59.4 & 5.79 & 10.42 & 1.78 \\
MS~MARCO & 67.5 & 11.12 & 20.01 & 3.01 \\
FEVER & 93.7 & 9.46 & 17.02 & 1.85 \\
Climate-FEVER & 93.7 & 9.46 & 17.02 & 1.85 \\
DBpedia & 64.2 & 5.54 & 9.98 & 1.53 \\
\bottomrule
\end{tabular}
\end{table}

\begin{table}[!htbp]
\centering
\footnotesize
\setlength{\tabcolsep}{3pt}
\caption{Physical first-stage storage. Entry sizes include identifiers and SAQ metadata. Database sizes include capacity padding, before PBC replication and cryptographic encoding; document text is a separate database.}
\label{tab:supp_storage}
\begin{tabular}{lrrrr}
\toprule
& Entry bytes & \multicolumn{2}{c}{Cluster database (GiB)} & Reduction \\
Corpus & SAQ1/2 & FP32 & SAQ2 & FP32/SAQ2 \\
\midrule
NQ & 140/244 & 11.52 & 0.91 & 12.61$\times$ \\
HotpotQA & 132/244 & 22.49 & 1.78 & 12.61$\times$ \\
MS~MARCO & 132/244 & 37.99 & 3.01 & 12.61$\times$ \\
FEVER & 140/244 & 23.28 & 1.85 & 12.61$\times$ \\
Climate-FEVER & 140/244 & 23.28 & 1.85 & 12.61$\times$ \\
DBpedia & 132/236 & 19.92 & 1.53 & 13.03$\times$ \\
\bottomrule
\end{tabular}
\end{table}

The SAQ encoder correction is at its 1-bit guard, from \texttt{num\_bits\_ > 1} to \texttt{num\_bits\_ > 0}. On the six BEIR corpora, capacity-bounded assignment moved 5.04--8.73\% of documents off their nearest centroid and never needed a fallback beyond their 64 nearest centroids; MIRACL needed one. The NQ client's approximately 45\,MiB of public metadata includes 12\,MiB of centroids, a 30.05\,MiB directory and 2.25\,MiB of rotation, and the client component times exclude fixture materialization. At $p=64,R=32$ the protocol moves 119.44\,MiB. Message lengths must be re-measured whenever a budget change changes the bucket shape.

For the baselines, Tiptoe scores one cluster under PCA-192 with five-bit integer slots and encoder-specific scaling, and its decrypted rankings match an exact integer-score oracle on all 400 queries; PACMANN walks its degree-32 graph for 20 steps along three paths toward $k=100$, under its native PCA-192 pipeline or our 768-dimensional adaptation. With their released encoder on NQ, the two reach 15.65 and 24.70 MRR@10 beside the released rows of Table~\ref{tab:eval_headline}, as means of three runs, and in the run we timed spend 0.144 and 0.080\,s per search in their online nearest-neighbor stage, PACMANN spending 0.0846\,s on DenseOn under the same PCA; these times exclude document retrieval and recurring preprocessing, and we measured nothing comparable for \ours{}, whose costs Section~\ref{sec:breakdown} accounts for by component. With the released batching, 68.38\% of the requested records arrive on NQ (68.39, 68.63 and 68.13\% in the three runs), 80.99\% on MS~MARCO, 78.23\% on HotpotQA, 57.58\% on FEVER, 57.50\% on Climate-FEVER and 60.02\% on DBpedia, and 552{,}377 of 768{,}000 on DenseOn at PCA-192 on NQ; in each of the three corrected runs all 768{,}000 requested records were issued, with graph-walk seeds 1, 2 and 3. Applying Piano to our own padded cluster database would give hints of 0.97, 1.69 and 21.25\,GiB for SAQ1, SAQ2 and FP32 on NQ, allowing 532 accesses per epoch.
\begin{table*}[!t]
\centering\small
\setlength{\tabcolsep}{2.6pt}
\caption{768-dimensional configurations of PACMANN and PILLAR, which we built: our embeddings without the PCA-192 transform, otherwise as the adaptations of Table~\ref{tab:eval_headline}, whose format this table follows; the two \ours{} rows are repeated from it for reference. Bold: the best value of each column, lowest for MiB and GiB.}
\label{tab:supp_768}
\begin{tabular}{@{}l *{7}{rr} rr@{}}
\toprule
& \multicolumn{2}{c}{NQ} & \multicolumn{2}{c}{HotpotQA} & \multicolumn{2}{c}{MS~MARCO} & \multicolumn{2}{c}{FEVER} & \multicolumn{2}{c}{C-FEVER} & \multicolumn{2}{c}{DBpedia} & \multicolumn{2}{c}{Wiki6M} & \multicolumn{2}{c}{NQ} \\
\cmidrule(lr){2-3}\cmidrule(lr){4-5}\cmidrule(lr){6-7}\cmidrule(lr){8-9}\cmidrule(lr){10-11}\cmidrule(lr){12-13}\cmidrule(lr){14-15}\cmidrule(l){16-17}
System & nDCG & Crec. & nDCG & Crec. & nDCG & Crec. & nDCG & Crec. & nDCG & Crec. & nDCG & Crec. & nDCG & Crec. & MiB & GiB \\
\midrule
\cite{zhou2025pacmann} 768 & 50.41 & \multirow{2}{*}{78.00} & 50.25 & \multirow{2}{*}{54.21} & 39.17 & \multirow{2}{*}{72.42} & 73.94 & \multirow{2}{*}{78.93} & 34.76 & \multirow{2}{*}{51.56} & 38.83 & \multirow{2}{*}{34.30} & 14.41 & \multirow{2}{*}{32.83} & 320.54 & \multirow{2}{*}{1.85} \\
\cite{zhou2025pacmann} 768 + CE & 55.75 & & 54.59 & & 38.76 & & 75.44 & & 38.62 & & 40.55 & & 20.46 & & 332.46 & \\[2pt]
\cite{nguyen2026pillar} 768 & 51.98 & \multirow{2}{*}{77.24} & 64.07 & \multirow{2}{*}{66.08} & \textbf{42.23} & \multirow{2}{*}{75.17} & 84.86 & \multirow{2}{*}{89.59} & 29.74 & \multirow{2}{*}{39.67} & 43.51 & \multirow{2}{*}{\textbf{39.12}} & n/a & \multirow{2}{*}{n/a} & \textbf{98.34} & \multirow{2}{*}{62.56} \\
\cite{nguyen2026pillar} 768 + CE & 56.44 &  & 68.25 &  & 41.25 &  & 86.52 &  & 32.45 &  & \textbf{45.07} &  & n/a & & 110.26 & \\
\midrule
Ours SAQ1 & 60.54 & 81.35 & 75.73 & 75.50 & 40.11 & 72.42 & \textbf{89.33} & 92.92 & \textbf{40.26} & 51.48 & 42.80 & 34.10 & 21.62 & 34.08 & 158.06 & \textbf{0.04} \\
Ours SAQ2 & \textbf{61.24} & \textbf{84.04} & \textbf{76.31} & \textbf{76.79} & 41.49 & \textbf{75.75} & \textbf{89.33} & \textbf{93.07} & 40.20 & \textbf{52.74} & 42.81 & 34.97 & \textbf{22.11} & \textbf{34.42} & 218.81 & \textbf{0.04} \\
\bottomrule
\end{tabular}
\end{table*}

The candidate recall after each slash in Table~\ref{tab:eval_headline} compares the candidate sets themselves. \ours{} with SAQ2 holds a larger share of the relevant documents among its 32 candidates than every baseline on every corpus except DBpedia, where PILLAR holds more, and leads PACMANN 768 by 0.67 points on DBpedia to 22.58 on HotpotQA. With SAQ1 it holds the same share as PACMANN 768 on MS~MARCO and less on Climate-FEVER and DBpedia, by 0.08 and 0.20 points, yet reranks to a higher nDCG@10 on all three, so candidate recall alone does not account for every difference in nDCG@10.

Our ColBERTv2 instance uses 128-dimensional token embeddings, documents capped at 180 tokens on MS~MARCO and 300 elsewhere, queries at 32 except 64 on Climate-FEVER, FP16 encoding with FP32 normalization and MaxSim, and partial-MaxSim candidate generation without PLAID pruning. Its published BEIR nDCG@10 values are 56.2, 66.7, 78.5, 17.6 and 44.6 on NQ, HotpotQA, FEVER, Climate-FEVER and DBpedia, which our runs reproduce closely enough to rule out a weakened instance.

For the private late-interaction implementation, each 64\,KiB page has an 8-byte header and as many token records as fit. Pages preserve the abstract cluster membership of Fig.~\ref{fig:protocol_late}. The number requested is a public upper bound, rather than the actual count for the selected clusters. At NQ, two cluster probes/token and $T_q=32$, the first of the three index builds produces 669/1{,}083 Stage~1 buckets for 1-/2-bit residuals, respectively. Stage~2 uses 12{,}288 buckets at $R=8{,}192$, and Stage~3 uses 15 for $K=10$. Those stages account for 339.73, 3{,}936.00 and 8.14\,MiB per search at one bit, and 549.96, 4{,}080.00 and 8.14 at two, the document retrieval round being shared. A 96\,KiB fresh key rides on each of the 12{,}972 and 13{,}386 requests, 1{,}216.13 and 1{,}254.94\,MiB of the totals. Full-field and byte equality were checked on the measured representative shapes. Quality at $R=256$ comes from the candidate sweep. The $R=256$ figures are a separate build and measurement, not the same shapes at a smaller count. Stage 2 there uses 384 buckets of 21{,}277 records against 12{,}288 buckets of 746, so its request grows from 311{,}296 to 425{,}984 bytes while its response is unchanged, and the per-search totals are 512.87 and 727.61\,MiB rather than the 471 and 686 that holding the shapes fixed would predict. Over the three builds the Stage~1 bucket counts average 699.7 and 1{,}138.3, and the per-search totals are 4{,}299.44 and 4{,}666.20\,MiB at $R=8{,}192$ and 528.44 and 755.70\,MiB at $R=256$. Stages 1 and 3 are untouched, since their bucket counts do not depend on $R$; we confirmed their directories and record counts are bit-identical, and the correctness gate passed 91 of 91 field-parity and byte-equality checks per configuration. The budgets are still not matched against our $R=32$.

\subsection{The LateOn Comparison}
\begin{table}[!htbp]
\centering\footnotesize
\setlength{\tabcolsep}{2.5pt}
\caption{LateOn against \ours{} on all six corpora, every document and the same 400 queries. nDCG@10 $\times100$; \ours{} is SAQ2 at $R=32$. \emph{Payload} is LateOn's stored centroid identifiers and residuals, \emph{Index} the shards we built, both in GiB, beside our capacity-padded SAQ2 cluster database. Neither is a PIR layout; the per-search communication of a padded LateOn layout is in Section~\ref{sec:comparison_late_interaction}.}
\label{tab:supp_lateon}
\begin{tabular}{@{}lrrrrrr@{}}
\toprule
& \multicolumn{3}{c}{nDCG@10} & \multicolumn{3}{c}{GiB} \\
\cmidrule(lr){2-4}\cmidrule(lr){5-7}
Corpus & \ours{} & 1-bit & 2-bit & \ours{} & Pay. & Index \\
\midrule
NQ & 61.24 & 60.09 & 62.02 & 0.91 & 8.93 & 21.41 \\
HotpotQA & 76.31 & 75.05 & 77.76 & 1.78 & 11.52 & 27.85 \\
MS~MARCO & 41.49 & 40.76 & 42.52 & 3.01 & 21.02 & 50.34 \\
FEVER & 89.33 & 90.71 & 92.20 & 1.85 & 20.29 & 48.57 \\
Climate-FEVER & 40.20 & 31.39 & 34.37 & 1.85 & 20.29 & 48.57 \\
DBpedia & 42.81 & 42.75 & 45.18 & 1.53 & 11.01 & 26.83 \\
\bottomrule
\end{tabular}
\end{table}

LateOn is a different checkpoint from ColBERTv2, so its token encodings and index are ours rather than reused; only the corpus text, query identifiers and relevance judgments are shared with the rest of this evaluation. It emits 128-dimensional token vectors at a document length of 300 and a query length of 32, and it stores 65.7 to 111.7 tokens per document across the six corpora, 266M on NQ and 627M on MS~MARCO.

The differences of LateOn minus \ours{} SAQ2 on the same 400 queries at two bits are $+2.87$ nDCG on FEVER, $+2.37$ on DBpedia, $-5.83$ on Climate-FEVER, $+0.78$ on NQ, $+1.45$ on HotpotQA and $+1.03$ on MS~MARCO. At one bit LateOn loses Climate-FEVER by 8.81 points.

Two implementation facts qualify Table~\ref{tab:supp_lateon}. First, each corpus is indexed as independent shards of about 425{,}000 to 450{,}000 documents, because the indexer returns the growing index to the accelerator on every addition and a single index stalled past 1.35M documents; each shard is built by one create call, searched, measured and deleted before the next, and retrieval takes the top 100 from every shard and merges them by MaxSim score. The shards therefore hold one centroid table each, so the index column is slightly above what one index would occupy, and the merge is an approximation on top of the per-shard approximation. For the five corpora beyond NQ no full index was ever resident: the column sums per-shard measurements. Climate-FEVER's 2-bit index alone is larger than the free space the run started with, so building shard by shard was necessary rather than preferable. The reported quality averages three independent index builds. Second, the payload column applies the accounting of Table~\ref{tab:eval_native_storage} to those token counts, so it is comparable with the ColBERTv2 rows; the gap between the two columns, a factor of about 2.4 at two bits, is what posting structure and identifier mappings add to a payload count in a real index. Section~\ref{sec:comparison_late_interaction} reports the per-search communication of a padded page layout built for it.

\subsection{The Released RAGtime-PIANO Backend}
\label{sec:supp_ragtime}
A client-preprocessing PIR such as Piano~\cite{zhou2024piano} trades a stored hint for cheap online queries, and how that trade goes depends on how a design cuts its corpus into records. The hint holds $\Theta(\sqrt{n}\,\mathrm{polylog}\,n)$ parities over $n$ records while the database holds $n$, and both scale with the record width, so the record count alone decides their ratio. \ours{} packs a padded cluster into one record, 4{,}096 of them on NQ, and Piano would hold a 1.69\,GiB hint against a 0.91\,GiB database, enough for about four searches per epoch. RAGtime-PIANO~\cite{januszewicz2026ragtime} stores one record per vector, 2.68M of them, so we built and ran its released Piano backend: its hint stays small, 2.34\,GiB against a 20.46\,GiB database, and is not what makes it expensive. The epoch budget is. Its released path requests every vector of every selected cluster rather than padding to a public count. Projected onto NQ at the 4{,}096 clusters and 100 cluster probes its own paper uses, a search asks for roughly 65{,}500 records against the 24{,}238 an epoch allows: it spends nearly three epochs on one search, each re-streaming that database in 45.9\,s, where we take about four searches from one.

We ran the public Piano backend of RAGtime-PIANO on synthetic databases of known content, one record per vector at its fixed 8\,KiB record width. The record width is a compile-time constant independent of what a record holds, and the client's vector path decodes a record as 768 double-precision values.

The correctness check inside the released client is commented out, so we compared its recovered records with the source ourselves. At $n=4{,}096$, $1{,}048{,}576$ and $2{,}681{,}468$, all twenty requested records matched byte for byte. Asking for more records than one hint epoch allows produces no error: at $n=4{,}096$, whose epoch allows 532 accesses, a list of 700 indices returned 532 correct records and the client reported normal completion, dropping the remaining 168. Any run whose request list exceeds the epoch budget therefore reports quality and timing for a truncated workload.

Table~\ref{tab:supp_ragtime} gives what the client reports at two database sizes. The hint column is the persistent client storage the client reports for itself, which counts a replacement database record for every backup set in addition to the two sets of parities, and matches the accounting behind our own cluster figures above; at the larger size the measured resident set is 5.01\,GiB, 2.14 times that hint, in line with the 2.16 to 2.18 we observed on our cluster layout. The released build completes setup at the smaller size unmodified, and fails at the larger one inside its own transport layer, attempting a 16{,}471{,}425-byte chunk against a 12{,}582{,}912-byte limit. We raised that constant to 96\,MiB in both binaries, changing two lines and nothing else, to obtain the second column. We did not build its homomorphic centroid stage, and we report no retrieval quality for it. The fetch count the main text projects uses its own published 4{,}096 clusters and 100 cluster probes and the mean occupancy those give on NQ, 654.7 vectors per cluster, rather than our capacity-padded 982; its own evaluation is at 65{,}000 documents, so carrying that layout to 2.68M is our extrapolation.

\begin{table}[!htbp]
\centering\footnotesize
\setlength{\tabcolsep}{3pt}
\caption{The released RAGtime-PIANO backend at two database sizes, one 8\,KiB record per vector. \emph{Budget}: accesses per hint epoch, $\lfloor\sqrt{n}\ln n\rfloor$; \emph{Hint}: the persistent client storage the client reports; \emph{Peak}: its measured resident set. The larger size needed the transport constant raised from 12 to 96\,MiB.}
\label{tab:supp_ragtime}
\begin{tabular}{@{}lrr@{}}
\toprule
& $n=1{,}048{,}576$ & $n=2{,}681{,}468$ \\
\midrule
Epoch budget & 14{,}195 & 24{,}238 \\
Local sets & 77{,}824 & 159{,}744 \\
Backup sets & 49{,}152 & 73{,}472 \\
Hint (GiB) & 1.35 & 2.34 \\
Client peak (GiB) & -- & 5.01 \\
Database (GiB) & 8.00 & 20.46 \\
Setup (s) & 20.9 & 45.9 \\
Setup streamed (MiB) & 8{,}192 & 20{,}949 \\
\bottomrule
\end{tabular}
\end{table}

\subsection{Baseline Communication, PIR Shapes and Timing Detail}
\label{sec:supp_pir_timing}
\begin{table}[!htbp]
\centering\footnotesize
\setlength{\tabcolsep}{2.5pt}
\caption{NQ communication accounting (MiB/search). Online is query-dependent; Pre. is per-search precomputable material; Epoch is recurring hint streaming. Totals use unrounded counters. Both document-retrieval endpoints are composed from measured message shapes, not integrated baseline timings.}
\label{tab:supp_baseline_traffic}
\begin{tabular}{@{}lrrrr@{}}
\toprule
System & Online & Pre. & Epoch & Total \\
\midrule
Tiptoe & 7.36 & 41.57 & 0.00 & 48.93 \\
Tiptoe + CE & 16.18 & 44.66 & 0.00 & 60.85 \\
PACMANN PCA-192 & 52.21 & 1.41 & 55.84 & 109.45 \\
PACMANN PCA-192 + CE & 61.03 & 4.50 & 55.84 & 121.37 \\
PACMANN 768 & 119.71 & 1.41 & 199.43 & 320.54 \\
PACMANN 768 + CE & 128.53 & 4.50 & 199.43 & 332.46 \\
\ours{} SAQ1 & 135.56 & 22.50 & -- & 158.06 \\
\ours{} SAQ2 & 196.31 & 22.50 & -- & 218.81 \\
\bottomrule
\end{tabular}
\par\smallskip
\begin{minipage}{\columnwidth}\footnotesize
SAQ2 minus baseline + CE nDCG (points): Tiptoe $+29.85$; PACMANN PCA-192 $+7.03$; PACMANN 768 $+5.49$.
\end{minipage}
\end{table}

\begin{table*}[!t]
\centering\small
\setlength{\tabcolsep}{4pt}
\caption{Communication on seven workloads (MiB/search): online, per-search precomputable and amortized epoch traffic, as in Table~\ref{tab:supp_baseline_traffic}, with the rows and parameters of Table~\ref{tab:eval_headline}.}
\label{tab:supp_comm_all}
\begin{tabular}{@{}l rrrrrrr@{}}
\toprule
System & NQ & HotpotQA & MS~MARCO & FEVER & Climate-FEVER & DBpedia & Wiki6M \\
\midrule
\multicolumn{8}{@{}l}{\emph{Released}} \\
Tiptoe~\cite{henzinger2023private} & 48.93 & 49.01 & 52.87 & 52.77 & 52.77 & 48.99 & n/a \\
PACMANN~\cite{zhou2025pacmann} & 66.83 & 84.85 & 107.78 & 89.74 & 89.74 & 81.08 & n/a \\
\midrule
\multicolumn{8}{@{}l}{\emph{Our adaptations (our embeddings)}} \\
\cite{henzinger2023private} & 48.93 & 49.01 & 52.87 & 52.77 & 52.77 & 48.99 & 52.79 \\
\cite{henzinger2023private} + CE & 60.85 & 66.93 & 67.04 & 66.93 & 66.93 & 66.91 & 66.95 \\
\cite{zhou2025pacmann} PCA-192 & 109.45 & 127.04 & 162.27 & 132.81 & 132.81 & 121.51 & 138.93 \\
\cite{zhou2025pacmann} PCA-192 + CE & 121.37 & 144.96 & 176.44 & 146.97 & 146.97 & 139.42 & 153.10 \\
\cite{zhou2025pacmann} 768 & 320.54 & 384.55 & 466.98 & 393.10 & 393.10 & 369.62 & 408.94 \\
\cite{zhou2025pacmann} 768 + CE & 332.46 & 402.47 & 481.15 & 407.27 & 407.27 & 387.53 & 423.11 \\
\midrule
Ours SAQ1 & 158.06 & 231.56 & 180.56 & 247.31 & 136.69 & 215.81 & 141.19 \\
Ours SAQ2 & 218.81 & 357.56 & 286.31 & 368.81 & 197.44 & 319.31 & 208.69 \\
\bottomrule
\end{tabular}
\end{table*}

\begin{table}[!t]
\centering\footnotesize
\setlength{\tabcolsep}{3pt}
\caption{Communication (MiB/search) and client storage (GiB) as designed, with PACMANN and PILLAR on Piano. Adaptations with CE.}
\label{tab:eval_comm}
\begin{tabular}{@{}lrrrrrr@{}}
\toprule
 & \multicolumn{2}{c}{NQ} & \multicolumn{2}{c}{MS~MARCO} & \multicolumn{2}{c}{MIRACL} \\
\cmidrule(lr){2-3}\cmidrule(lr){4-5}\cmidrule(l){6-7}
System & MiB & GiB & MiB & GiB & MiB & GiB \\
\midrule
\emph{Released} \\
Tiptoe~\cite{henzinger2023private} & \textbf{48.93} & \textbf{\boldmath$<$0.01} & \textbf{52.87} & \textbf{\boldmath$<$0.01} & \textbf{61.31} & \textbf{\boldmath$<$0.01} \\
PACMANN~\cite{zhou2025pacmann} & 66.83 & 0.52 & 107.78 & 1.02 & 186.73 & 2.13 \\
PILLAR$^\dagger$~\cite{nguyen2026pillar} & 98.42 & 4.55 & 134.33 & 8.07 & 287.21 & 17.25 \\
\midrule
\emph{Our adaptations} \\
\cite{henzinger2023private} + CE & 60.85 & \textbf{\boldmath$<$0.01} & 67.04 & \textbf{\boldmath$<$0.01} & 79.80 & \textbf{\boldmath$<$0.01} \\
\cite{zhou2025pacmann} + CE & 121.37 & 0.52 & 176.44 & 1.02 & 285.20 & 2.13 \\
\cite{nguyen2026pillar} + CE & 59.54 & 30.92 & 81.00 & 49.39 & 143.25 & 123.86 \\
\midrule
Ours SAQ1 & 158.06 & 0.04 & 180.56 & 0.11 & 329.06 & 0.41 \\
Ours SAQ2 & 218.81 & 0.04 & 286.31 & 0.11 & 527.06 & 0.41 \\
\bottomrule
\end{tabular}
\end{table}

\begin{table*}[!t]
\centering\scriptsize
\setlength{\tabcolsep}{3pt}
\caption{InsPIRe per bucket query on each PIR database: the fullest bucket, ten queries after one warmup. Queries: bucket queries per search (PACMANN asks its 144 buckets in each of 20 rounds). Server, client and setup in core-seconds, peak memory in GiB and message sizes in KiB, all per bucket.}
\label{tab:supp_swap}
\begin{tabular}{@{}llrrrrrrrr@{}}
\toprule
Corpus & PIR database & Queries & Records $\times$ bytes & Server & Client & Setup & Memory & Up & Down \\
\midrule
NQ & PACMANN graph records & 2{,}880 & 56{,}022 $\times$ 896 & 0.195 & 0.116 & 42.7 & 1.9 & 352 & 12 \\
 & PILLAR tree level 0 & 24 & 183{,}750 $\times$ 136 & 0.184 & 0.124 & 39.2 & 2.1 & 320 & 12 \\
 & PILLAR tree level 1 & 264 & 46{,}916 $\times$ 136 & 0.168 & 0.113 & 24.4 & 1.2 & 304 & 12 \\
 & PILLAR tree level 2 & 9{,}600 & 8{,}618 $\times$ 136 & 0.165 & 0.112 & 23.8 & 1.2 & 304 & 12 \\
 & PILLAR tree leaves & 9{,}600 & 47{,}250 $\times$ 10 & 0.166 & 0.112 & 24.0 & 1.2 & 304 & 12 \\
 & PILLAR embedding blocks & 384 & 2{,}765 $\times$ 6{,}144 & 0.149 & 0.125 & 39.1 & 2.1 & 320 & 24 \\
 & \ours{} clusters & 192 & 88 $\times$ 239{,}612 & 1.103 & 0.137 & 918.2 & 25.6 & 304 & 756 \\
 & Documents, $R=32$ & 48 & 164{,}995 $\times$ 2{,}048 & 0.428 & 0.130 & 269.6 & 8.7 & 416 & 12 \\
 & Documents, $K=10$ & 15 & 502{,}243 $\times$ 2{,}048 & 0.676 & 0.139 & 343.2 & 9.6 & 544 & 12 \\
\midrule
MS~MARCO & PACMANN graph records & 2{,}880 & 183{,}828 $\times$ 896 & 0.184 & 0.120 & 75.2 & 3.7 & 416 & 12 \\
 & PILLAR tree level 0 & 24 & 308{,}052 $\times$ 136 & 0.185 & 0.112 & 39.4 & 2.0 & 352 & 12 \\
 & PILLAR tree level 1 & 816 & 33{,}167 $\times$ 136 & 0.165 & 0.112 & 23.9 & 1.2 & 304 & 12 \\
 & PILLAR tree level 2 & 9{,}600 & 16{,}441 $\times$ 136 & 0.165 & 0.112 & 23.5 & 1.2 & 304 & 12 \\
 & PILLAR tree leaves & 9{,}600 & 94{,}073 $\times$ 10 & 0.169 & 0.113 & 23.9 & 1.2 & 304 & 12 \\
 & PILLAR embedding blocks & 384 & 8{,}828 $\times$ 6{,}144 & 0.190 & 0.114 & 70.4 & 3.4 & 352 & 24 \\
 & \ours{} clusters & 96 & 147 $\times$ 790{,}076 & 3.827 & 0.197 & 2969.9 & 80.3 & 304 & 2472 \\
 & Documents, $R=32$ & 48 & 542{,}549 $\times$ 2{,}048 & 1.142 & 0.129 & 622.0 & 17.6 & 544 & 12 \\
 & Documents, $K=10$ & 15 & 1{,}654{,}074 $\times$ 2{,}048 & 1.719 & 0.145 & 897.9 & 21.4 & 800 & 12 \\
\midrule
MIRACL & PACMANN graph records & 2{,}880 & 682{,}610 $\times$ 896 & 0.353 & 0.121 & 154.2 & 6.0 & 544 & 12 \\
 & PILLAR tree level 0 & 24 & 1{,}127{,}762 $\times$ 136 & 0.214 & 0.124 & 74.1 & 3.7 & 416 & 12 \\
 & PILLAR tree level 1 & 3{,}024 & 63{,}085 $\times$ 136 & 0.166 & 0.112 & 23.9 & 1.2 & 320 & 12 \\
 & PILLAR tree level 2 & 9{,}600 & 89{,}076 $\times$ 136 & 0.166 & 0.112 & 24.0 & 1.2 & 320 & 12 \\
 & PILLAR tree leaves & 9{,}600 & 461{,}718 $\times$ 10 & 0.166 & 0.124 & 23.8 & 1.2 & 304 & 12 \\
 & PILLAR embedding blocks & 384 & 32{,}490 $\times$ 6{,}144 & 0.210 & 0.114 & 74.7 & 3.7 & 416 & 24 \\
 & \ours{} clusters & 192 & 286 $\times$ 734{,}932 & 3.498 & 0.191 & 2785.4 & 75.0 & 304 & 2304 \\
 & Documents, $R=32$ & 48 & 2{,}015{,}507 $\times$ 2{,}048 & 1.704 & 0.134 & 1116.5 & 21.7 & 800 & 12 \\
 & Documents, $K=10$ & 15 & 6{,}152{,}754 $\times$ 2{,}048 & 5.951 & 0.148 & 3683.9 & 57.7 & 1312 & 24 \\
\midrule
 & PILLAR Bin, 2{,}048 of 600{,}000 rows & -- & 2{,}048 $\times$ 193{,}000 & 0.955 & 0.133 & 753.7 & 20.9 & 304 & 612 \\
 & PILLAR Bin, 4{,}096 of 600{,}000 rows & -- & 4{,}096 $\times$ 193{,}000 & 1.032 & 0.132 & 759.7 & 21.7 & 320 & 612 \\
\bottomrule
\end{tabular}
\end{table*}

Table~\ref{tab:supp_comm_all} repeats this accounting on the six BEIR corpora and Wiki6M. Each InsPIRe round is measured on its fullest public bucket: text rounds hold the corpus's own 2\,KiB records, and cluster rounds hold random records of the exact padded width, since message sizes depend only on the public shape; on NQ the real SAQ2 cluster store gives the same bytes. Every message size was identical across the three measured queries. PACMANN's online traffic counts the sub-queries its corrected client issues.
Table~\ref{tab:eval_warm_pir} retains representative-bucket measurements. The four-core group measures three targets once each after one excluded warmup and preprocesses the database once per shape. The older 60-core group is a separate control; core allocations are resources made available, not measurements of utilized CPU time. The backend uses invertible 15-bit record encoding at plaintext modulus 65{,}535 and the measured interpolation/packing path. Fresh key material is serialized per bucket. These checks add no security guarantee beyond the main protocol's batch PIR assumptions.

\begin{table}[!htbp]
\centering\footnotesize
\setlength{\tabcolsep}{2pt}
\caption{Warm InsPIRe measurements per representative NQ bucket, not search latency. \emph{Records}, \emph{B/record}: the padded public shape; times in seconds; \emph{Upload/Download} in KiB, the upload including a 96\,KiB fresh key. First group: the $R=32$ setting and the $K=10$ document round, four server and four client cores; second group: the full-budget control and the ColBERTv2 stages, 60 server cores.}
\label{tab:eval_warm_pir}
\resizebox{\columnwidth}{!}{%
\begin{tabular}{@{}lrrrrrr@{}}
\toprule
Stage & Records & B/record & \shortstack[r]{Server\\preprocessing} & \shortstack[r]{Server\\evaluation} & Wall & \shortstack[r]{Upload/\\Download} \\
\midrule
\multicolumn{7}{l}{\ours{} SAQ2, $R=32$, four server cores} \\
Clusters $p=64$ & 147 & 239{,}612 & 264.88 & 1.078 & 1.238 & 304/756 \\
Clusters $p=128$ & 88 & 239{,}612 & 267.15 & 1.088 & 1.251 & 304/756 \\
\shortstack[l]{Candidate\\documents $R=32$} & 164{,}995 & 2{,}048 & 73.49 & 0.421 & 0.553 & 416/12 \\
\shortstack[l]{Final\\documents $K=10$} & 502{,}243 & 2{,}048 & 85.82 & 0.575 & 0.720 & 544/12 \\
\addlinespace
\multicolumn{7}{l}{SAQ1, $p=R=256$, 60 server cores} \\
Cluster & 47 & 137{,}484 & 61.63 & 0.687 & 0.831 & 304/432 \\
Text & 21{,}277 & 2{,}048 & 18.63 & 0.132 & 0.273 & 352/12 \\
\addlinespace
\multicolumn{7}{l}{SAQ2, $p=R=256$, 60 server cores} \\
Cluster & 47 & 239{,}612 & 104.78 & 1.083 & 1.237 & 304/756 \\
\addlinespace
\multicolumn{7}{l}{ColBERTv2 1-bit, 60 server cores} \\
Cluster & 842 & 65{,}536 & 32.56 & 0.370 & 0.519 & 304/216 \\
Tokens & 746 & 6{,}004 & 15.31 & 0.147 & 0.287 & 304/24 \\
Text & 502{,}243 & 2{,}048 & 46.11 & 0.569 & 0.714 & 544/12 \\
\addlinespace
\multicolumn{7}{l}{ColBERTv2 2-bit, 60 server cores} \\
Cluster & 695 & 65{,}536 & 29.31 & 0.358 & 0.507 & 304/216 \\
Tokens & 746 & 10{,}804 & 19.20 & 0.137 & 0.280 & 304/36 \\
\bottomrule
\end{tabular}}
\end{table}

\begin{table*}[!t]
\centering\scriptsize
\setlength{\tabcolsep}{3pt}
\caption{As Table~\ref{tab:supp_swap}, for the other four text corpora.}
\label{tab:supp_swap_more}
\begin{tabular}{@{}llrrrrrrrr@{}}
\toprule
Corpus & PIR database & Queries & Records $\times$ bytes & Server & Client & Setup & Memory & Up & Down \\
\midrule
HotpotQA & PACMANN graph records & 2{,}880 & 109{,}231 $\times$ 896 & 0.155 & 0.115 & 72.2 & 3.6 & 352 & 12 \\
 & PILLAR tree level 0 & 24 & 482{,}883 $\times$ 136 & 0.156 & 0.114 & 72.0 & 3.3 & 352 & 12 \\
 & PILLAR tree level 1 & 480 & 68{,}240 $\times$ 136 & 0.168 & 0.114 & 24.2 & 1.2 & 320 & 12 \\
 & PILLAR tree level 2 & 9{,}600 & 12{,}731 $\times$ 136 & 0.168 & 0.114 & 24.4 & 1.2 & 304 & 12 \\
 & PILLAR tree leaves & 9{,}600 & 49{,}157 $\times$ 10 & 0.166 & 0.115 & 24.0 & 1.2 & 304 & 12 \\
 & PILLAR embedding blocks & 384 & 5{,}316 $\times$ 6{,}144 & 0.194 & 0.115 & 39.3 & 2.1 & 352 & 24 \\
 & \ours{} clusters & 192 & 88 $\times$ 467{,}752 & 2.207 & 0.192 & 1797.7 & 48.3 & 304 & 1464 \\
 & Documents, $R=32$ & 48 & 321{,}557 $\times$ 2{,}048 & 0.628 & 0.128 & 307.1 & 9.4 & 544 & 12 \\
 & Documents, $K=10$ & 15 & 979{,}859 $\times$ 2{,}048 & 1.276 & 0.130 & 643.1 & 17.4 & 544 & 12 \\
\midrule
FEVER & PACMANN graph records & 2{,}880 & 112{,}967 $\times$ 896 & 0.168 & 0.119 & 72.7 & 3.6 & 352 & 12 \\
 & PILLAR tree level 0 & 24 & 614{,}340 $\times$ 136 & 0.190 & 0.124 & 71.8 & 3.6 & 352 & 12 \\
 & PILLAR tree level 1 & 504 & 87{,}981 $\times$ 136 & 0.169 & 0.117 & 24.3 & 1.2 & 320 & 12 \\
 & PILLAR tree level 2 & 9{,}600 & 18{,}520 $\times$ 136 & 0.165 & 0.114 & 23.9 & 1.2 & 304 & 12 \\
 & PILLAR tree leaves & 9{,}600 & 85{,}583 $\times$ 10 & 0.170 & 0.116 & 23.9 & 1.2 & 304 & 12 \\
 & PILLAR embedding blocks & 384 & 5{,}503 $\times$ 6{,}144 & 0.195 & 0.116 & 39.9 & 2.1 & 352 & 24 \\
 & \ours{} clusters & 192 & 88 $\times$ 484{,}100 & 2.188 & 0.172 & 1851.1 & 50.1 & 304 & 1524 \\
 & Documents, $R=32$ & 48 & 332{,}704 $\times$ 2{,}048 & 0.594 & 0.131 & 309.5 & 9.5 & 544 & 12 \\
 & Documents, $K=10$ & 15 & 1{,}013{,}899 $\times$ 2{,}048 & 0.955 & 0.135 & 401.5 & 11.5 & 800 & 12 \\
\midrule
Climate-FEVER & PACMANN graph records & 2{,}880 & 112{,}968 $\times$ 896 & 0.155 & 0.114 & 71.3 & 3.3 & 352 & 12 \\
 & PILLAR tree level 0 & 24 & 614{,}340 $\times$ 136 & 0.154 & 0.112 & 72.7 & 3.7 & 352 & 12 \\
 & PILLAR tree level 1 & 504 & 88{,}082 $\times$ 136 & 0.169 & 0.114 & 24.4 & 1.3 & 320 & 12 \\
 & PILLAR tree level 2 & 9{,}600 & 18{,}533 $\times$ 136 & 0.169 & 0.112 & 24.3 & 1.3 & 304 & 12 \\
 & PILLAR tree leaves & 9{,}600 & 85{,}581 $\times$ 10 & 0.171 & 0.119 & 24.2 & 1.3 & 304 & 12 \\
 & PILLAR embedding blocks & 384 & 5{,}503 $\times$ 6{,}144 & 0.191 & 0.114 & 39.0 & 1.9 & 352 & 24 \\
 & \ours{} clusters & 96 & 147 $\times$ 484{,}100 & 2.189 & 0.171 & 1867.9 & 50.1 & 304 & 1524 \\
 & Documents, $R=32$ & 48 & 332{,}704 $\times$ 2{,}048 & 0.575 & 0.124 & 306.6 & 9.5 & 544 & 12 \\
 & Documents, $K=10$ & 15 & 1{,}013{,}903 $\times$ 2{,}048 & 0.907 & 0.138 & 389.6 & 11.4 & 800 & 12 \\
\midrule
DBpedia & PACMANN graph records & 2{,}880 & 96{,}704 $\times$ 896 & 0.165 & 0.113 & 70.3 & 3.4 & 352 & 12 \\
 & PILLAR tree level 0 & 24 & 495{,}285 $\times$ 136 & 0.152 & 0.112 & 71.5 & 3.6 & 352 & 12 \\
 & PILLAR tree level 1 & 432 & 72{,}734 $\times$ 136 & 0.180 & 0.118 & 24.2 & 1.2 & 320 & 12 \\
 & PILLAR tree level 2 & 9{,}600 & 12{,}196 $\times$ 136 & 0.162 & 0.112 & 24.9 & 1.2 & 304 & 12 \\
 & PILLAR tree leaves & 9{,}600 & 47{,}675 $\times$ 10 & 0.167 & 0.113 & 24.0 & 1.2 & 304 & 12 \\
 & PILLAR embedding blocks & 384 & 4{,}729 $\times$ 6{,}144 & 0.182 & 0.116 & 68.6 & 3.1 & 320 & 24 \\
 & \ours{} clusters & 192 & 88 $\times$ 400{,}732 & 1.815 & 0.163 & 1552.6 & 41.6 & 304 & 1260 \\
 & Documents, $R=32$ & 48 & 284{,}939 $\times$ 2{,}048 & 0.613 & 0.133 & 305.4 & 9.8 & 544 & 12 \\
 & Documents, $K=10$ & 15 & 867{,}909 $\times$ 2{,}048 & 1.131 & 0.130 & 635.3 & 17.6 & 544 & 12 \\
\bottomrule
\end{tabular}
\end{table*}

\begin{table*}[!t]
\centering\small
\setlength{\tabcolsep}{5pt}
\caption{Cost per search on the PIR of \ours{}, seven text corpora, adaptations without CE: MiB and server core-s, multiples of \ours{} in parentheses.}
\label{tab:supp_swap_all}
\begin{tabular}{@{}l rr rr rr@{}}
\toprule
 & \multicolumn{2}{c}{PACMANN~\cite{zhou2025pacmann}} & \multicolumn{2}{c}{PILLAR~\cite{nguyen2026pillar}} & \multicolumn{2}{c}{Ours SAQ2} \\
\cmidrule(lr){2-3}\cmidrule(lr){4-5}\cmidrule(l){6-7}
Corpus & MiB & core-s & MiB & core-s & MiB & core-s \\
\midrule
NQ & 1{,}031.89 (4.7) & 571.9 (2.5) & 6{,}151.39 (28.1) & 3{,}291.5 (14.2) & 218.81 & 232.4 \\
HotpotQA & 1{,}031.89 (2.9) & 465.4 (1.0) & 6{,}238.30 (17.4) & 3{,}389.8 (7.5) & 357.56 & 453.8 \\
MS~MARCO & 1{,}215.64 (4.2) & 556.6 (1.3) & 6{,}338.24 (22.1) & 3{,}442.6 (8.2) & 286.31 & 422.2 \\
FEVER & 1{,}035.64 (2.8) & 498.6 (1.1) & 6{,}249.83 (16.9) & 3{,}395.1 (7.6) & 368.81 & 448.5 \\
Climate-FEVER & 1{,}035.64 (5.2) & 459.7 (1.9) & 6{,}249.83 (31.7) & 3{,}435.9 (14.5) & 197.44 & 237.7 \\
DBpedia & 1{,}031.89 (3.2) & 492.2 (1.3) & 6{,}210.74 (19.5) & 3{,}335.5 (8.8) & 319.31 & 377.9 \\
MIRACL & 1{,}583.32 (3.0) & 1{,}105.1 (1.5) & 7{,}250.04 (13.8) & 3{,}861.0 (5.1) & 527.06 & 753.5 \\
\bottomrule
\end{tabular}
\end{table*}

The current NQ Stage~1 shape has 88 padded records of 239{,}612 bytes; Stage~2 has 164{,}995 records of 2{,}048 bytes. Duplicate hash destinations are stored only once, explaining why total occupied slots can be below $3N$. Every query nevertheless accesses all the public buckets. The fixed-shape byte accounting includes the empty-bucket dummies.

Using the representative means, the sequential server evaluation estimate is
\[
192(1.087986)+48(0.420566)=229.08\ \mathrm{s},
\]
and the client-local PIR estimate is
\[
192(0.138012)+48(0.103445)=31.46\ \mathrm{s}.
\]
The latter includes key/query generation, serialization and answer recovery, and excludes server wait. Subtracting server evaluation from client-clock round time would mix other server and transport work into the client estimate. Likewise, equal bucket times with different allocated core counts do not by themselves establish CPU core-seconds or ideal parallel speedup. Measured as CPU time, server evaluation costs 1.062 core-seconds per cluster bucket and 0.432 per text bucket, so a search requires about 225 server core-seconds. The database-dependent server preprocessing measured per bucket in Table~\ref{tab:eval_cost} gives the sequential estimate
\[
\begin{aligned}
&192(267.154526)+48(73.492403)\\
&\qquad=54{,}821.30\ \mathrm{s}\approx15.2\ \mathrm{hours}.
\end{aligned}
\]
The terms count the 192 cluster and 48 candidate-text buckets, each preprocessed once. This is a sum of representative-bucket timings before online queries, excluding embedding and indexing; it is not parallel wall-clock time.

Table~\ref{tab:eval_comm} gives the cost of each system as designed, with PACMANN and PILLAR on Piano, and Table~\ref{tab:supp_swap} the per-bucket measurements behind the main cost table, where both are costed on InsPIRe with the PBC batching of \ours{}: PACMANN issues 144 bucket queries in each of its 20 graph rounds, and PILLAR one query per bucket of each tree level and of its embedding database; a baseline row adds the $K=10$ document round and a + CE row the $R=32$ round instead. Table~\ref{tab:supp_swap_more} gives the same measurements for the other four text corpora and Table~\ref{tab:supp_swap_all} the resulting cost per search on all seven. The server time of the graph-record bucket of PACMANN moved by up to 25\% between runs, so its rows are the mean of three runs; every other bucket was measured in one run. Each PIR database is measured on its fullest bucket, with random records of the exact width, on the cores and with the binary of Table~\ref{tab:eval_warm_pir}; for databases above 40 million rows the bucket holds the mean load plus four standard deviations. One-time server preprocessing, summed over the buckets of the first stage, takes 1.7 core-hours for PACMANN, 133.8 for PILLAR and 49.0 for \ours{} on NQ, and its peak resident memory, summed over those buckets, is 0.27, 24.3 and 4.8\,TiB: PACMANN's small records are cheaper to preprocess than our cluster records. The PACMANN adaptation rows of the main quality tables use its graph walks with every requested record delivered, as a PIR without hint misses returns them; with its Piano client, which loses 0.07 to 0.72\% of the issued records, nDCG@10 differs by at most 0.26 points and Crecall@32 by at most 0.28. The 768-dimensional PACMANN rows of Table~\ref{tab:supp_768} were measured with the Piano client. For \ours{} this measurement gives 232 server core-seconds per search on NQ, against 225 in the earlier run above. The two PILLAR Bin rows measure scaled-down buckets of its $t=250$ configuration at 192 dimensions; a full bucket holds 600{,}000 such rows.

\subsection{More AToMiC Examples}
\begin{figure*}[p]
\centering
\definecolor{exrel}{RGB}{0,140,0}
\definecolor{exnot}{RGB}{205,0,0}
\definecolor{exunj}{RGB}{160,160,160}
\definecolor{exqbg}{RGB}{243,243,243}
\definecolor{exkey}{RGB}{0,70,170}
\newcommand{\exkey}[1]{\textcolor{exkey}{#1}}
\newcommand{\eximg}[2]{\setlength{\fboxsep}{0pt}\setlength{\fboxrule}{1.2pt}\parbox[c][2.9cm][c]{4.3cm}{\centering\fcolorbox{#2}{white}{\includegraphics[width=4.2cm,height=2.75cm,keepaspectratio]{arXiv/photos/atomic/#1}}}}
\newcommand{\exlbl}[3]{{\footnotesize\textbf{#1}\enspace\textcolor{#2}{#3}}}
\newcommand{\exquery}[1]{\multicolumn{4}{@{}c@{}}{\setlength{\fboxsep}{3pt}\colorbox{exqbg}{\parbox{17.2cm}{\raggedright\sffamily\scriptsize\textbf{Query:}\enspace #1}}}}
\setlength{\tabcolsep}{2pt}
\begin{tabular}{@{}cccc@{}}
\exquery{Feminism. Demographics. According to 2014 Ipsos poll covering 15 developed countries, 53 percent of respondents \exkey{identified as feminists}, and 87 percent agreed that ``women should be treated equally to men in all areas based on their competency, not their gender''. However, only 55 percent of women agreed that they have ``full equality with men and the freedom to reach their full dreams and aspirations''. \ldots} \\[3pt]
\eximg{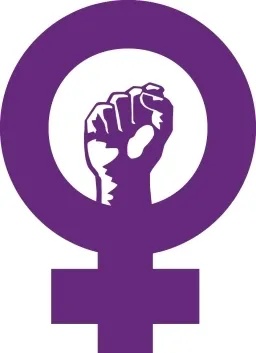}{exrel} & \eximg{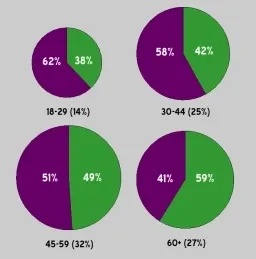}{exunj} & \eximg{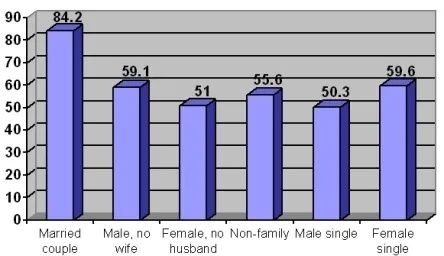}{exunj} & \eximg{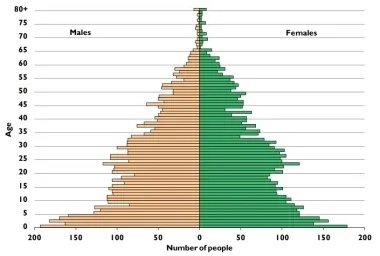}{exunj} \\
\exlbl{\ours{}}{exrel}{relevant, grade 1} & \exlbl{PILLAR}{exunj}{not judged} & \exlbl{PACMANN}{exunj}{not judged} & \exlbl{Tiptoe}{exunj}{not judged} \\[10pt]
\exquery{Organism. Definitions. An organism may be defined as \exkey{an assembly of molecules functioning as a more or less stable whole} that exhibits the properties of life. Dictionary definitions can be broad, using phrases such as ``any living structure, such as a plant, animal, fungus or bacterium, capable of growth and reproduction''. Many definitions exclude viruses and possible man-made non-organic life forms, as viruses are dependent on the biochemical machinery of a host cell for reproduction. \ldots} \\[3pt]
\eximg{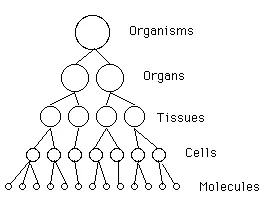}{exrel} & \eximg{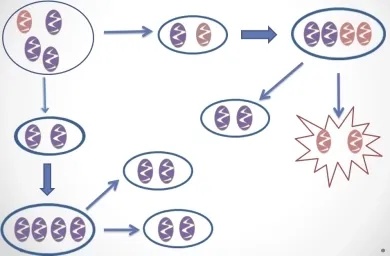}{exunj} & \eximg{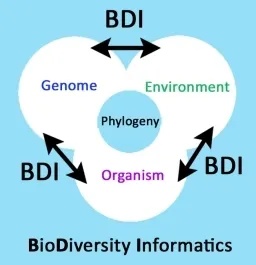}{exnot} & \eximg{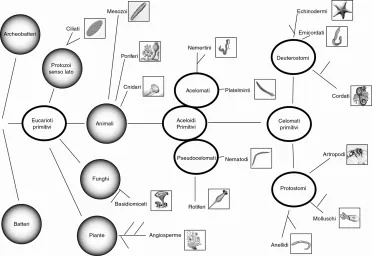}{exunj} \\
\exlbl{\ours{}}{exrel}{relevant, grade 1} & \exlbl{PILLAR}{exunj}{not judged} & \exlbl{PACMANN}{exnot}{not relevant} & \exlbl{Tiptoe}{exunj}{not judged} \\[10pt]
\exquery{State (polity). Definition. There is no academic consensus on the definition of the state. The term ``state'' refers to a set of different, but interrelated and often overlapping, theories about a certain range of political phenomena. According to Walter Scheidel, mainstream definitions of the state have the following in common: ``\exkey{centralized institutions that impose rules, and back them up by force, over a territorially circumscribed population}; a distinction between the rulers and the ruled; \ldots} \\[3pt]
\eximg{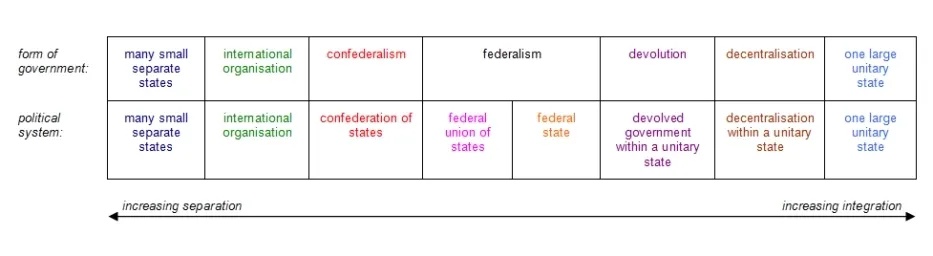}{exrel} & \eximg{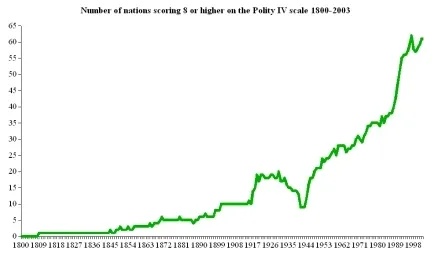}{exnot} & \eximg{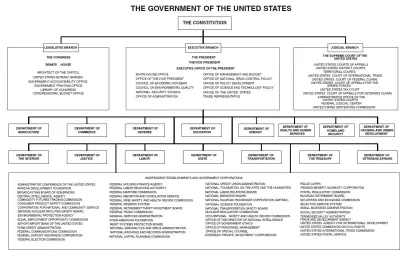}{exunj} & \eximg{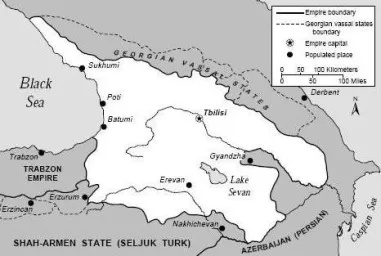}{exunj} \\
\exlbl{\ours{}}{exrel}{relevant, grade 1} & \exlbl{PILLAR}{exnot}{not relevant} & \exlbl{PACMANN}{exunj}{not judged} & \exlbl{Tiptoe}{exunj}{not judged} \\
\end{tabular}
\Description{Three more AToMiC text-to-image queries, each followed by the top-ranked image of every system and its NIST judgment; only the image of \ours{} is judged relevant.}
\caption{Three more AToMiC queries in the format of Fig.~\ref{fig:atomic_examples}, on which the top image of \ours{} is judged relevant and none of the others' is, in all three builds of every system. With the Robotics query of Fig.~\ref{fig:atomic_examples}, they are four of the five queries where this holds in all builds; in the fifth, unjudged baseline images show the queried subject. Image credits: Appendix~\ref{sec:image_credits}.}
\label{fig:supp_atomic_examples}
\end{figure*}

Fig.~\ref{fig:supp_atomic_examples} shows three AToMiC queries beyond the two of Fig.~\ref{fig:atomic_examples}, in the same format and after the same reranker.

\subsection{What Each Figure Is, Placement Simulation and Reproducibility Scope}
\label{sec:supp_placement}
\label{sec:scope}
Quality figures are ranked outputs on the stated queries and times are arithmetic means under the stated core allocations. Communication is computed from measured serialized lengths and fixed padded counts, including dummies and keys but excluding transport framing. The baselines' document-retrieval composition, their epoch amortization, our sequential sums and the RAGtime-PIANO epoch projection are arithmetic over measured parts rather than integrated runs, and no end-to-end search latency is measured for any system in this paper. Maximum matching placed every request in all 5{,}600 audited query-stage cases. Neither that audit nor the simulation below bounds the $\delta$ of Definition~\ref{def:pir}, which quantifies over an index sequence an adversary picks, and a failed placement drops the unplaceable indices while every fixed-shape bucket is still queried, costing correctness rather than privacy. Finally, the evaluation measures retrieval rather than the answer quality of a RAG deployment that would consume the returned documents.

A separate random-placement simulation reports 3{,}595, 64 and zero failed batches in one million trials each at $B=10,32,128$, respectively, using $\lceil1.5B\rceil$ buckets, three hash choices and maximum matching. Unplaced indices are dropped; every public bucket is still accessed. The observed frequencies are $3.595\times10^{-3}$, $6.4\times10^{-5}$ and zero. This is a Monte Carlo statement about random placement, not a guarantee for every batch under a fixed public hash layout. The data include the log and its hash.

The machine-readable evidence accompanying this evaluation records query identifiers, per-query contrasts, source hashes, configuration metadata and component summaries used to regenerate its tables and figure. Estimator-only metrics are stored per query. Baseline + CE controls use each baseline's actual ranked outputs and the same 400 query identifiers. The PACMANN PCA-192 rerun additionally records the unmodified public configuration and its observed record-recovery counter.

\section{Image Credits}\label{sec:image_credits}
The images in Fig.~\ref{fig:atomic_examples} and Fig.~\ref{fig:supp_atomic_examples} are Wikimedia files distributed with AToMiC~\cite{yang2023atomic}, used under their own licenses and not covered by the license of this paper. Images not listed below are in the public domain.
Robotics, PILLAR: ESA, ``Justin and Paolo ESA383363'', CC BY-SA 3.0 IGO;
Ganges, \ours{}: Nataraja, ``River Ganges and tributaries'', CC BY-SA 3.0;
Feminism, \ours{}: Dianakc, ``Woman-power-logo'', CC BY-SA 4.0;
Feminism, PACMANN: BrendelSignature, ``Homeownership by household type'', CC BY-SA 3.0;
Feminism, Tiptoe: Braginjohn, population pyramid of Nauru, 2011, CC BY-SA 4.0;
Organism, PILLAR: Sarahalyceh, ``Homoplasmy'', CC BY-SA 4.0;
Organism, PACMANN: Losos et al., ``Biodiversity informatics'', CC BY 2.5;
State (polity), \ours{}: Federalunion, ``The pathway of regional integration or separation'', CC BY-SA 3.0.

\end{document}